\documentclass[11pt]{article}
\usepackage[margin=1in]{geometry}
\usepackage[utf8]{inputenc}
\usepackage[T1]{fontenc}
\usepackage{amsmath}
\usepackage{amsfonts}   
\usepackage{mathabx}    
\usepackage{graphicx}
\usepackage{float}
\usepackage{outlines}
\usepackage[dvipsnames]{xcolor}
\usepackage[authoryear,round]{natbib}
\usepackage[hidelinks]{hyperref}

\newcommand{\bX}{\boldsymbol{X}}

\newcommand{\bZ}{\boldsymbol{Z}}

\title{Prediction of Time-in-Range from Time-Series Data with Missingness: An Application to Inpatient Continuous Glucose Monitoring}
\author{Qi Yu$^{1}$, Guillermo E. Umpierrez$^{2}$, and Limin Peng$^{1,*}$\\
$^{1}$Department of Biostatistics and Bioinformatics, Emory University, Atlanta, Georgia, U.S.A.\\
$^{2}$Department of Medicine, Emory University, Atlanta, Georgia, U.S.A.\\
$^{*}$Corresponding author: lpeng@emory.edu}
\date{}

\begin{document}
\maketitle

\begin{abstract}
Continuous glucose monitoring (CGM) is increasingly used in U.S. hospitals for diabetes management, with Time-in-Range (TIR), defined as the proportion of time that glucose readings fall within a prespecified target range, serving as an important measure of glycemic control. Accurate prediction of TIR and identification of important predictors can inform individualized treatment decisions and provide insight into individual differences in inpatient glycemic status. A practical challenge is that inpatient CGM trajectories are often incompletely observed due to short, variable monitoring durations, potentially introducing nonignorable bias into conventional analyses. In this work, we address this challenge by integrating a missingness-adjusted mean TIR estimator into a random forest (RF) prediction framework.
The proposed procedure retains the flexibility of RF  to accommodate high-dimensional predictors, nonlinear associations, and complex interactions, while providing data-driven measures of predictor importance. 
We extend the proposed framework to dynamic prediction, allowing it to capture day-to-day shifts in TIR associated with historical glycemic excursions and other time-varying factors.
Extensive simulation studies demonstrate accurate prediction and robust variable-selection performance under realistic missing-data mechanisms. Application to an inpatient CGM study shows improved predictive accuracy compared to benchmark approaches and identifies clinically meaningful predictors of glycemic control. 
\end{abstract}

\noindent\textbf{Keywords:} Continuous glucose monitoring (CGM); Missing data; Time-in-range (TIR); Prediction; Random Forest.

\section{Introduction}
\label{sec:intro}

Continuous glucose monitoring (CGM) enables real-time tracking of glucose levels and 
is increasingly used in U.S. hospitals for diabetes management \citep{Tian2023, Korytkowski2022, ADA2026}.
One commonly used summary measure from CGM is time-in-range (TIR), defined as the proportion of time that glucose readings fall within a target range (e.g.,  70--180 mg/dL). TIR has been shown to correlate with long-term diabetes outcomes \citep{battelino2019clinical, beck2019validation, diaTribe2022}, making it a valuable endpoint for clinical care and research. Accurate prediction of TIR using individual patient information can guide tailored clinical decision-making for inpatient diabetes care.

However, several challenges complicate the development of reliable TIR analyses. Inpatient CGM trajectories often have short and variable monitoring durations because observation is constrained by a patient's length of stay. CGM may also be interrupted by device malfunction, sensor removal, or other disruptions. These give rise to a complex missing-data structure involving both intermittent and monotone missingness. As demonstrated in \citet{Yu2024}, 
such incompletely observed CGM glucose trajectories, particularly given the generally non-stationary glucose excursions of hospitalized patients, would
not adequately represent the underlying complete trajectories. 
Consequently, naively training TIR prediction models based on inpatient CGM data without properly accounting for  data missingness can yield biased results.

In addition, TIR is bounded between 0 and 1. Many existing studies have used standard linear regression \citep[e.g.,][]{castaneda2022predictors,sun2023tir,castaneda2024time}; however, predictions from such models are not naturally constrained to this range.
 Even when regression models are adapted to accommodate the bounded nature of TIR, they typically impose pre-specified relationships between predictors and TIR which can be restrictive for real data. 

In this work,  we propose a novel random forest-based approach for TIR prediction which seamlessly addresses the aforementioned limitations. Random forest (RF) \citep{breiman2001random} is a flexible ensemble learning tool that can  accommodate complex
data structures such as nonlinear effects and interactions among individual predictors, and has demonstrated strong
empirical success in improving prediction performance and variable selection. An intuitive RF approach is to naively calculate each patient's TIR as the proportion of observed CGM readings within the target range and use this quantity as the training outcome for growing the RF. A critical concern, however, is that this naively calculated outcome may deviate substantially from the true TIR in the presence of the mixed types of missingness commonly encountered in inpatient CGM studies. The resulting bias can then propagate to predictions from the tree grown based on  these biased outcomes, as clearly demonstrated in our simulation studies. To address this issue, we propose incorporating a missingness-adjusted mean TIR estimator \citep{Yu2024} directly into the tree node-splitting rule. This approach corrects for bias induced by incomplete CGM trajectories, while retaining RF's flexibility to accommodate high-dimensional predictors, nonlinear associations, and complex interactions. Because the adopted mean TIR estimator is naturally bounded between 0 and 1, the resulting RF predictions also respect this constraint. 

The new RF-based framework also enables variable selection to identify important contributors to cross-individual variation in TIR, as well as dynamic prediction, such as prediction of next-day TIR using historical CGM summaries. Specifically, we introduce a depth-based importance score that quantifies the influence of each predictor according to its position and contribution to tree-based splits \citep{loh2021variable, donnelly2023rashomon, chamma2024statistically}. For dynamic prediction, we propose to incorporate rolling-window features derived from historical glucose profiles and time-varying covariates.

We further propose a novel bagging-based approach to evaluate the predictive performance of the proposed RF method in real-data settings, where the underlying true TIR may be unobserved due to incomplete CGM trajectories. This exemplifies a practical strategy for assessing model performance when a gold-standard outcome is unavailable and, in the current setting, enhances the practical utility of the proposed work.

The remainder of the paper is organized as follows. Section~\ref{sec:method} introduces the methodology, including the missingness-adjusted mean TIR estimator, the proposed RF procedure, and its extension to dynamic prediction. Section~\ref{sec:simulation} presents the simulation studies that  evaluate the empirical performance of the proposed methods and compare them with  practical alternatives, including standard random forests, Lasso regression, and support vector regression. In Section~\ref{sec:realdata}, we demonstrate the practical utility of the proposed method by applying it to a real inpatient CGM dataset. Section~\ref{sec:remarks} concludes with a summary and future directions.

\section{The Proposed Method}
\label{sec:method}
\subsection{Data and Notation}
\label{sec:Method-background}
Consider time-in-range (TIR), defined as the percentage of time that glucose readings fall within a pre-specified glucose range $G$ (e.g., 70--180 mg/dL) over a time interval $[0, \tau]$ (e.g., $\tau=7$ days).  Let $\mathcal{T} = \{0 = t_1 < t_2 < \dots < t_K = \tau\}$ denote the set of time points when a CGM sensor is set to produce glucose readings over $[0, \tau]$ (e.g., a 5-minute  equally spaced time grid). We represent a completely observed CGM trajectory as a right-continuous, piecewise constant function that changes only at the time points in $\mathcal{T}$, denoted by $Y(t)$. An individual TIR can be expressed mathematically as
 \(
W \doteq \int_0^{\tau} I\left(Y(t) \in G\right) \, dt/\tau,
\)
where $I(\cdot)$ is the indicator function. 

In inpatient settings, the observed CGM trajectories are often incomplete due to reasons such as short hospital stays or device errors. Let $C$ denote the time at the end of CGM. If $C < \tau$, then CGM readings for $t \in (C, \tau]$ are unavailable, resulting in monotone missingness. To capture intermittent missingness  before $C$,  let $\delta^*(t)$ denote the  indicator of CGM availability at time $t \in [0, C]$. We define the overall missingness indicator as $\delta(t) = \delta^*(t) I(t \leq C)$, which accounts for both types of missingness.

Let $\bZ$ be a vector of covariates representing potential predictors that for example, capture individual demographic and clinical characteristics. For a sample of $n$ patients, 
the observed data consist of
\(
\left\{ \delta_i(t), C_i, \delta_i(t)Y_i(t), \bZ_i: t \in [0, \tau] \right\}_{i=1}^n,
\)
where the subscript $i$ indicates sample analogues.

\subsection{Missingness-Adjusted Estimator of Mean TIR}
\label{sec:Method-Estimation}

To estimate mean TIR, $\mu_W \doteq E(W)$, \citet{Yu2024} proposed to utilize a probabilistic representation, 
$ \mu_W = \frac{1}{\tau} \int_0^{\tau} p_G(t) \, dt$, where  $p_G(t) = \Pr(Y(t) \in G)$. This representation enlightens the direction of estimating $\mu_W$ via estimating $p_G(t)$. This provides a useful perspective for borrowing information across individuals to recover the missing glucose readings. 

Specifically, under reasonable missing-at-random assumptions:
(M1) $\delta^*(t)$ is independent of $C$ and $Y(t)$ and (M2) $C$ is independent of $Y(t)$ conditional on covariates $\bZ$,  we can estimate $p_G(t)$ by
$$
    \widehat{p}_G(t) = \frac{\sum_{i=1}^n \delta_i(t) I(Y_i(t) \in G) / \widehat{p}_{C,i}(t)}{\sum_{i=1}^n \delta_i(t) / \widehat{p}_{C,i}(t)},
$$
where $\widehat{p}_{C,i}(t)$ denotes an estimate for $\Pr(t \leq C_i | \bZ_i)$, for example, derived based on Cox proportional hazards regression for $C_i$. This naturally leads to a consistent estimator of $\mu_W$, given by
\begin{equation}
\widehat{\mu}_W = \frac{1}{\tau} \int_0^{\tau} \widehat{p}_G(t) \, dt.
\label{eq:meanTIRest}
\end{equation}
When $\bZ_i$ includes a large number of covariates, regularized regression approach, such as the Lasso-Cox model, can be employed to estimate $\widehat{p}_{C}(t)$. Note that $\widehat\mu_W$, by its construction,  is always bounded between $0$ and $1$. Asymptotic consistency of $\widehat\mu_W$ was established in \citet{Yu2024}.

\subsection{Random Forest Based Prediction Framework}
\label{sec:Tree-Overview}

Random forest (RF) is a flexible ensemble learning method that combines predictions from multiple decision trees constructed using bootstrap samples \citep{breiman2001random, ishwaran2008random}. Each tree is grown by recursively splitting the data into subsets based on covariate values, and the final prediction is obtained by averaging the tree-specific predictions across the ensemble. RF is widely used in practice because of its ability to accommodate complex nonlinear associations and interactions among covariates.

Applying RF to TIR prediction using inpatient CGM data, however, faces a subtle but important challenge. As discussed earlier, many hospitalized patients do not have CGM observations throughout the pre-specified interval $[0,\tau]$; consequently, their true TIR outcomes are unavailable for training the prediction model. A naive RF approach is to use the proportion of available glucose readings that fall within the target range as a surrogate for the true TIR and then apply the standard  RF algorithm. However, as demonstrated in our simulation studies, the naive approach can lead to  inaccurate TIR prediction.


Our main idea for a new RF procedure is to adopt a tree node-splitting rule that maximizes the difference in estimated mean TIRs between child nodes.  Leveraging the missingness-adjusted mean TIR estimator, we derive a node splitting criterion that properly address CGM data missingness, namely,  $
\Delta \widehat{\mu}_W \doteq \left| \widehat{\mu}_{W, \text{left}} - \widehat{\mu}_{W, \text{right}} \right|$, where $\widehat{\mu}_{W, \text{left}} $ and $\widehat{\mu}_{W, \text{rightt}}$ denote the mean TIR estimator, $\widehat\mu_W$, computed within the left and right child nodes respectively. 

%
%
%
%
%
%
%
%
%

The proposed RF algorithm for TIR prediction is outlined as follows.

\paragraph{Step 1: Tree Construction.}
\begin{enumerate}
\item [For $b=1$ to $B$:]
    \item[(a)] Draw a bootstrap sample of size $n$ from the training data.
    \item[(b)] Grow a tree $T_b$ using the bootstrapped sample:
    \begin{itemize}
        \item[(i)] At each node, randomly select $q$ candidate variables from the $p$ available covariates (e.g., $q = \lfloor p/3 \rfloor$).
        \item[(ii)] Determine the optimal split by maximizing differences in the estimated mean TIR between child nodes,  $\Delta \widehat{\mu}_W$, which can be computed using the estimator in Section~\ref{sec:Method-Estimation}.
        \begin{itemize}
            \item[(a)] For continuous variables, the split point is chosen from observed values.
            \item[(b)] For categorical variables, the split is selected from non-empty subsets of observed categories.
        \end{itemize}
        \item[(iii)] Recursively repeat the splitting process until a predefined stopping criterion is met (e.g., minimum node size $n_{\text{min}}$ or maximum tree depth $d_{\text{max}}$).
    \end{itemize}
    \item [End for.]
\end{enumerate}

\paragraph{Step 2: Aggregation}
For a new observation $\mathbf{z}^*$, TIR is predicted by averaging across $B$ trees:
\begin{equation}
    \mu_W^{(P)}(\mathbf{z}^*) = \frac{1}{B} \sum_{b=1}^B \widehat{\mu}_{W, h_b(\mathbf{z}^*)},
    \label{eq:RF-aggregate}
\end{equation}
where $h_b(\mathbf{z}^*)$ denotes the terminal node of tree $b$ containing $\mathbf{z}^*$.

\subsection{Hyperparameter Tuning}
\label{sec:Hyperparameter-Tuning}

The predictive performance of the proposed RF procedure depends on selecting optimal hyperparameters that balance predictive accuracy and model complexity. We tune the following parameters: (1) number of trees $B$; (2) maximum tree depth $d_{\text{max}}$,;(3) minimum node size $n_{\text{min}}$; (4) number of candidate covariates $q$ at each split; and (5) rolling window size $k$ for dynamic prediction (see Section~\ref{sec:Dynamic-Prediction}).

To tune these parameters, we use a repeated shuffle-split cross-validation procedure. In each repetition, the data are randomly divided into training (e.g., 70\%) and test (30\%) sets. Within the training set, K-fold cross-validation is used to select the hyperparameters, and prediction error is then evaluated on the test set. This procedure is repeated $S$ times. Final hyperparameters are chosen based on either the most frequently selected values or the lowest mean prediction error across the $S$ repetitions.

Because some individual TIR outcomes are unobserved due to incomplete CGM trajectories, standard prediction error measures cannot be directly applied. We therefore propose a new prediction error measure, described in Section~\ref{sec:Prediction-Error}.

To predict TIR for a new patient, we recommend  growing the RF on the entire dataset using the selected hyperparameters and using the resulting model as the final prediction model. This approach leverages all available information to improve model stability and predictive performance in practice.

\subsection{Dynamic Prediction of Next-Day TIR}
\label{sec:Dynamic-Prediction}

We extend the proposed random forest framework to dynamic prediction, allowing the model to be updated as new CGM data become available. This extension is also  useful for capturing day-to-day shifts in glucose patterns associated with ongoing interventions, medications, diet, or physical activity. The procedure is outlined below.

\paragraph{Step 1: Feature Construction}

For each individual and each day $d$, we construct a covariate vector $\mathbf{X}_d$ summarizing glucose history and patient characteristics:
\begin{enumerate}
    \item[(a)] Let $\mathbf{Y}(d)$ denote the glucose values collected from day 1 through day $d$:
    \[
    \mathbf{Y}(d) = \{ Y(t) : t \in \bigcup_{j=1}^{d} \mathcal{T}_j \},
    \]
    where $\mathcal{T}_j$ represents the CGM time points on day $j$.
    
    \item[(b)] From $\mathbf{Y}(d)$, compute rolling summary statistics over the past $k$ days. For example,
    \begin{itemize}
        \item[(i)] mean and standard deviation of glucose on each of the past $k$ days;
        \item[(ii)] rolling mean and standard deviation across all $k$ days combined.
    \end{itemize}
    
    \item[(c)] Combine the derived glycemic features with baseline covariates $\bZ$:
    \[
    \mathbf{X}_d = \left\{ \text{summary statistics of } \mathbf{Y}(d), \, \bZ \right\}.
    \]
    Other time-varying covariates, such as updated treatment information, can be incorporated into $X_d$
  in the same manner.
\end{enumerate}

\paragraph{Step 2: Model Training and Forecasting}

To predict next-day TIR, we adopt the following training and forecasting procedure:
\begin{enumerate}
    \item[(a)] For each day $d$ in the training set, construct the predictor $\mathbf{X}_d$ as in Step 1.  
    \item[(b)] Extract the CGM trajectory on day $d+1$, denoted by $\{Y(t) : t \in \mathcal{T}_{d+1}\}$.  
    \item[(d)] Train the random forest model using the pairs $\left\{ (\mathbf{X}_d, \{Y(t): t \in \mathcal{T}_{d+1}\}) \right\}$. Tune the model using the procedures in Section~\ref{sec:Hyperparameter-Tuning}.
    \item[(e)] Given a new individual with CGM until day $d$, we compute $\mathbf{X}_d$ and use the trained model from Step 2(d) to predict TIR for day $d+1$. 
\end{enumerate}


The rolling-window feature construction allows the model to adapt to short-term fluctuations in glucose dynamics while maintaining computational efficiency. 
In inpatient settings, where CGM follow-up is typically short, the number of observed days $d$ may be small. In such cases, we recommend setting the rolling window size $k = d$. This allows all available CGM history to contribute to prediction and avoids discarding potentially relevant information from the observed glucose trajectory.

\subsection{Variable Importance and Variable Selection}
\label{sec:Variable-Importance}

It is of practical interest to understand which predictors contribute more to prediction, motivating the assessment of variable importance within the RF framework. Traditional importance measures, such as permutation importance, often fail to capture structural aspects of decision trees \citep{chen2007forest, hu2021genetic, chen2022depth}. Depth-based importance reflects the hierarchical influence of variables, where those appearing closer to the root have a greater impact. Additionally, it accounts for the magnitude of TIR differences at each split, ensuring that impactful splits are emphasized regardless of depth.

To identify  important predictors of individual TIR based on the proposed method, we introduce a depth-based importance metric tailored to the proposed random forest framework, incorporating both split depth and splitting strength. 

Specifically, for each tree $T_b$, the importance of variable $j$ is computed as:
\begin{equation}
    I(T_b, j) = \sum_{n \in N_j^{(b)}} 2^{-D(n)} \Delta\widehat{\mu}_W(n),
\end{equation}
where $N_j^{(b)}$ is the set of nodes where variable $j$ is used, $D(n)$ is the node depth (with root nodes assigned $D = 0$), and $\Delta\widehat{\mu}_W(n)$ is the mean TIR difference between child nodes at node $n$. Averaging across all trees provides the overall forest-level importance:
\begin{equation}
    I_{\text{forest}}(j) = \frac{1}{B} \sum_{b=1}^{B} I(T_b, j).
    \label{eq:depth_importance}
\end{equation}

Variable selection is performed according to the ranking of the  importance scores. Variables of higher importance scores are prioritized for interpretation and downstream analysis.

\subsection{Prediction Error Evaluation}
\label{sec:Prediction-Error}
Prediction accuracy is often assessed by comparing true and predicted outcomes. For example,  
mean absolute error (MAE) of TIR prediction is defined as
    $\frac{1}{n} \sum_{i=1}^n \left| W_i - \mu_W^{(P)}(\mathbf{Z}_i) \right|$,
where $W_i$ is the true TIR for individual $i$, and $\mu_W^{(P)}(\mathbf{Z}_i)$ is the predicted TIR based on covariates $\mathbf{Z}_i$. However, incompletely observed CGM trajectories complicate direct evaluation of such prediction error because the true TIR values, $W_i$'s, are unobserved for some individuals. 

To address this complication, we propose a bagging approach which  incorporates the missingness-adjusted mean TIR estimator to assess the prediction accuracy of the  proposed TIR prediction.
Specifically, we randomly draw $L$ subsamples $\Delta_l$ 
from the test set ($l=1,\ldots, L$). For each subsample $\Delta_l$, we estimate the mean TIR by the estimator in \eqref{eq:meanTIRest}, denoted by $\hat{\mu}_{W, \Delta_l}$. We propose to measure the prediction error by 
\begin{equation}
     \frac{1}{L} \sum_{l=1}^{L} \left| \hat{\mu}_{W, \Delta_l} - n_l^{-1} \sum_{i \in \Delta_l} \mu_W^{(P)}(\mathbf{Z}_i) \right|.
    \label{eq:prederror}
\end{equation}
When predictions, $\mu_W^{(P)}(\bZ_i)$'s, are close to the true individual TIR values, by the consistency of the mean TIR estimator $\hat\mu_{W,\Delta_l}$, we anticipate each absolute deviation inside the summation in expression \eqref{eq:prederror} would be small; therefore \eqref{eq:prederror} serves as a meaningful accuracy metric for the proposed TIR prediction.
 

\section{Simulation Study}
\label{sec:simulation}

We conduct extensive simulation studies to evaluate the finite-sample performance of the proposed method under various realistic scenarios. Our approach is compared against several benchmark methods to assess its predictive accuracy and variable selection performance.

\subsection{Data Generation and Simulation Setup}
\label{sec:simulation_setup}

We generate CGM glucose trajectories mimicking realistic inpatient CGM data.  Specifically, we generate them from a Gaussian process, $\mathcal{GP}(\mu(t), k(t, t'))$. The covariance function is a periodic kernel,
\[
    k(t, t') = \sigma^2 \exp\left(-\frac{2}{l^2} \sin^2\left(\pi \frac{|t - t'|}{p}\right)\right),
\] 
where $\sigma$ controls amplitude, $l$ is the length-scale, and $p = 1440$ minutes reflects the 24-hour glucose cycle. We fix $l = 1$ for smooth variation.
The mean function is $\mu(t) = \mu_0(t) + f_1(\mathbf{X})$, where $\mu_0(t) = 210 - 17t/2016$ for $0 \leq t < 10080$ and $\mu_0(t) = 125$ for $10080 \leq t \leq 12960$, representing a gradual decline in glucose during acute care followed by stabilization. Then $Y(t)$ is realized from the Gaussian process at 5-minute intervals, consistent with standard CGM collection protocols.

In this set-up, $f_1(\mathbf{X})$ depicts how individual characteristics in covariates $\bX$ influence the CGM trajectories. 
Covariates $\mathbf{X} = (x_1, \dots, x_{100})^\top$ are generated from a multivariate normal distribution with zero mean and AR(1) covariance $\boldsymbol{\Sigma}$, where $\text{Cov}(x_i, x_j) = 0.5^{|i-j|}$. 
We consider three scenarios with different specifications of $f_1(\mathbf{X})$:

\textbf{Scenario 1 (Linear):} $f_1(\mathbf{X}) = x_1 + x_2 + \dots + x_9$.

\textbf{Scenario 2 (Nonlinear):} $f_1(\mathbf{X}) = x_1^2 + \exp(-x_2^2) + x_3 x_4 - x_5 x_6$.

\textbf{Scenario 3 (Complex):} $f_1(\mathbf{X}) = -\sin(2x_1) + \exp(-x_2^2) - (2x_3 - 1)^2 + \cos(2x_4)$.

\textbf{Scenario 4 (Grouped and Dispersed Predictors):} 
\[
    f_1(\mathbf{X}) = x_1 + x_{11} + x_{21} + x_{31} + x_{70} + x_{80} + x_{90} + x_{100}.
\]

\textbf{Scenario 5 (Mixed Dependence):}
\[
    f_1(\mathbf{X}) = x_1 + x_2 + x_3 + x_4 + x_5 + x_{90} + x_{99} + x_{100}.
\]
These five scenarios represent a range of signal structures. Scenarios 1--3 represent increasingly complex functional relationships, ranging from linear additive effects to nonlinear interactions and more complex transformations. Scenarios 4 and 5 focus on linear additive effects and are mainly designed to compare scenarios under different predictor dependence structures, with signals distributed across both moderately correlated and weakly correlated regions of the feature space. 



We first induce intermittent missing data for the generated CGM glucose trajectories. Specifically, to mimic the real data example in Section \ref{sec:realdata}, we generate the start time of an intermittent missing-data period from
an exponential distribution with mean equal to 3424 minutes, and then generate the duration  of the missing period 
from a uniform distribution ranging from 10 and 70 (minutes). This determines when CGM readings are missing and thus $\delta^*(t)$.

Next, we generate $C_i$ from a Cox model:
\(
    \lambda_C(t \mid \mathbf{Z}(t)) = \lambda_0(t) \exp\left(\mathbf{Z}(t)^\top \boldsymbol{\beta}_0\right),
\)
where $\mathbf{Z}(t) = (z(t), x_1, x_2)^\top$, and $z(t)$ is the average observed glucose from the previous day as of time $t$ (which equals $0$ when $t$ indicates a time point during the first day) divided by 100. 
The baseline hazard is $\lambda_0(t) = \frac{1}{2}t^{-1/2}$, with $\boldsymbol{\beta}_0 = (-1, -1, -1)^\top$. The overall missingness indicator is calculated as $\delta(t) = \delta^*(t) I(t \leq C)$.

%
%

For each scenario, we consider sample sizes of $n$ = 150, 250, and 350, and generate 500 replicates for each configuration.
The generated CGM data prior to imposing missingness are also used in the simulations to assess the impact of missing data on TIR prediction.

%
%
%
%

\subsection{Parameter Tuning and Benchmark Methods}
\label{sec:benchmark}

We tune hyperparameters following the procedure in Section~\ref{sec:Hyperparameter-Tuning}. Parameters include:

\begin{outline}
\1[] \textbf{(T1)} Number of trees: 100, 200, 500; \textbf{(T2)} Maximum tree depth: 5, 7, 10;
\1[] \textbf{(T3)} Minimum samples per split: 5, 15, 30;  \textbf{(T4)} Feature proportion: 0.3, 0.5, 0.7, 1.
\end{outline}

Each simulation run uses an 80/20 train-test split. Models are trained on the training set with 5-fold cross-validation and evaluated using the prediction error metric defined in Section~\ref{sec:Prediction-Error}. For computational efficiency, we use a single shuffled partition per replicate.

We compare the proposed method against the following benchmark approaches:

\begin{outline}
    \1[] \textbf{(RF1) Random Forest with Naive mean TIR Estimator:}  an RF procedure which is the same as the proposed one except that  the missingness-adjusted mean TIR estimator is replaced by the naive mean TIR estimator, $n^{-1}\sum_{i=1}^n \widecheck W_i$, where
    \[
        \widecheck{W}_i = \frac{\int_0^\tau I(Y_i(t) \in G) \delta_i(t) \, dt}{\int_0^\tau \delta_i(t) \, dt}.
    \]
    
    \1[] \textbf{(RF2) Standard Random Forest:}  the standard RF procedure  using $\widecheck{W}_i$'s as training outcomes and  the tuning parameters specified in (T1)--(T4). 
    
    \1[] \textbf{(SVR) Support Vector Regression:} SVR with training outcomes $\widecheck{W}_i$'s.  The kernel type is tuned with linear and radial basis function.

    \1[] \textbf{(Lasso) Lasso Regression:}  $\ell_1$ penalize linear regression with outcomes, $\text{logit}(\widecheck{W}_i)$'s. The penalty parameter is tuned over $\{0.01, 0.1, 1\}$.

\end{outline}

Tuning for all benchmarks following the same repeapted shuffle-split cross validation procedure as described in Section~\ref{sec:Hyperparameter-Tuning}

\subsection{Model Evaluation in Simulation Studies}
\label{sec:simu_evaluation}

Predictive accuracy is assessed using the mean squared error (MSE):
\[
\text{MSE} = \frac{1}{n} \sum_{i=1}^{n} \left( y_i - \hat{y}_i \right)^2,
\]
where $y_i$ is the true TIR (computed with complete CGM trajectories available in the simulations) and $\hat{y}_i$ is the predicted TIR.

Variable selection is evaluated by computing the proportion of true signal variables among the top 10 ranked by:
(i) the proposed depth-based importance score in \eqref{eq:depth_importance} for the proposed random forest and the benchmark RF1,
(ii) a modified permutation-based importance score \citep{altmann2010permutation} for benchmark RF2, and
(iii) Lasso coefficient magnitudes for benchmark Lasso.

\subsection{Simulation on Dynamic Prediction}
\label{sec:dunamic_prediction}

We assess the dynamic prediction framework described in Section~\ref{sec:Dynamic-Prediction}. At each day $d$, the model predicts next-day TIR using rolling-window summaries of past {$d$} days of glucose and baseline covariates.
{Rolling summary statistics include those exemplified in Step 1(b) of the procedure described in Section~\ref{sec:Dynamic-Prediction}.} The random forest is trained and tuned using the same cross-validation framework as before. Model performance is evaluated using MSE for next-day predictions. Benchmark comparisons include the methods described in Section~\ref{sec:benchmark}. 

\subsection{Simulation Results}

We evaluate the performance of the proposed method and four benchmark approaches across all simulation scenarios. Each method is applied to predict 7-day TIR for the target glycemic range of 70--180 mg/dL. 
We present results for $n=350$ in this subsection, while results for $n=150$ and $250$ are provided in the Supplementary Materials.

\begin{figure}[h]
    \centering
    \includegraphics[width=0.95\linewidth]{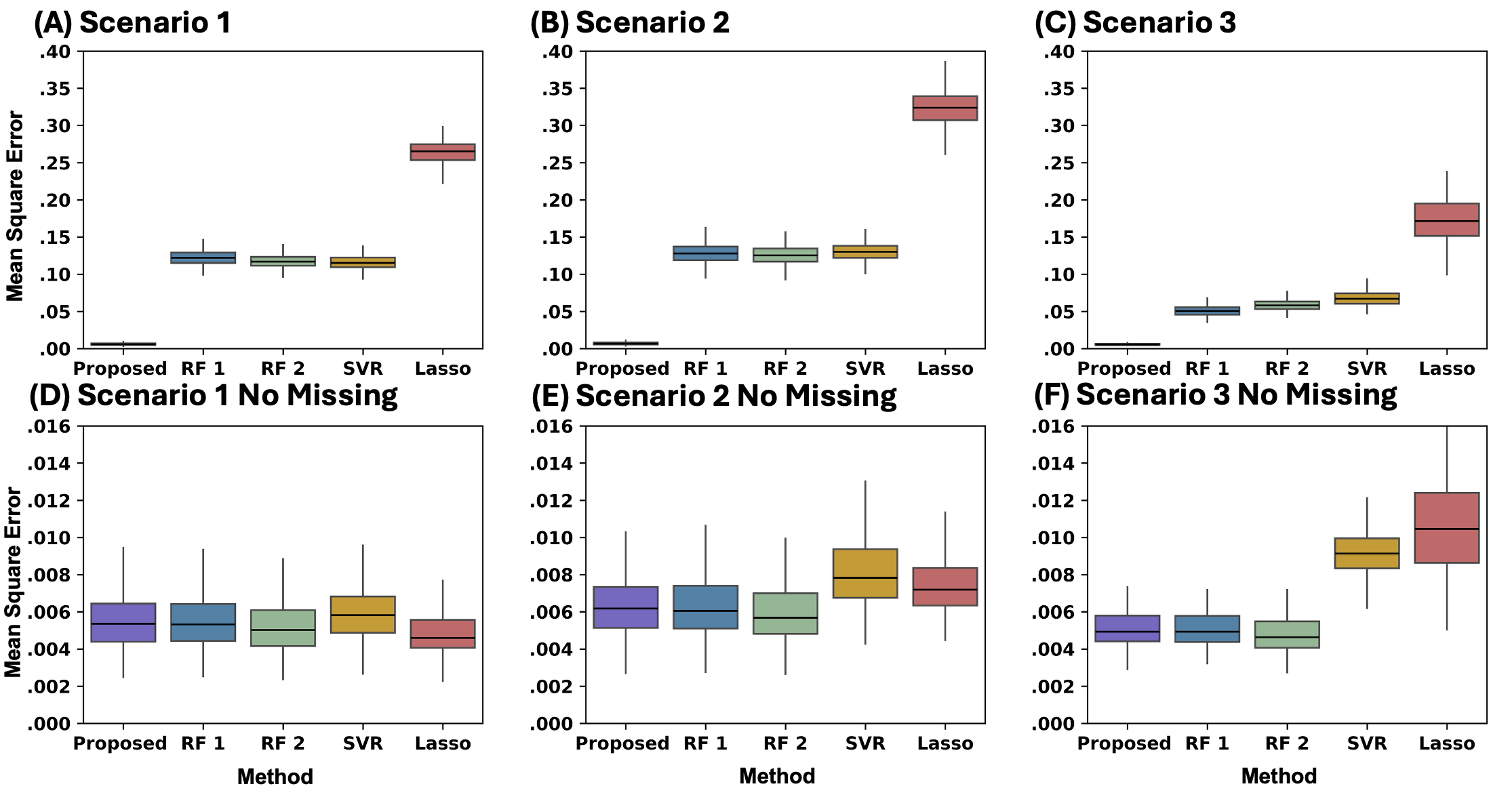}
    \caption{Box plots of mean squared error (MSE) with $n=350$ across Scenarios 1--3 before and after imposing missingness on the CGM data. Panels (A)--(C): Scenarios with missing data; (D)--(F): Scenarios with complete CGM data. Methods compared include the proposed approach, two random forest variants (RF1, RF2), support vector regression (SVR), and Lasso regression (Lasso).}
    \label{fig:MSE_350}
\end{figure}

In Figure~\ref{fig:MSE_350}, we compares the predictive performance of the proposed method with the four benchmark methods in terms of 7-day TIR prediction in Scenarios 1--3. Panels A--C present box-plots of the MSEs based on the simulated data after imposing missingness, while Panels D--E present the corresponding results based on the complete simulated data prior to imposing missingness.  In the presence of missing CGM data (Panels A--C), the proposed method consistently achieves the lowest MSE across all three scenarios. RF1, RF2, and SVR generally exhibit comparable but higher prediction error, whereas Lasso performs substantially worse, with both larger MSEs and greater variability. When complete CGM data are available (Panels D--F), the MSE decreases across all methods as expected. Nevertheless, the proposed method remains highly competitive, achieving performance comparable to or better than that of the benchmark methods. Of note,  the three RF-based methods have similar performance while clearly outperforming SVR and Lasso under the complex nonlinear structure in Scenario 3. The results from Panels A--C and Panels D--F suggest that the proposed method offers clear advantages over the other RF-based methods through its ability to account for missing CGM data, while providing additional advantages over Lasso regression and SVR through the inherent flexibility of RF in accommodating complex covariate--outcome relationships.

Simulation results for Scenarios 1--3 with $n=150$ and $n=250$ are presented in Figures S1--S2 of the Supplementary Material. Simulation results for Scenarios 4--5 with $n=150, 250$, and 250 are presented in Figures S3--S5. 
These additional simulation results yield findings consistent with those reported here.


To evaluate variable selection performance, we use box-plots to summarize the proportions of true signal variables among 
the top 10 variables identified as most  important by the proposed method, RF1, RF2, and Lasso. We similarly consider the data setting after and prior to imposing missing data. The results for Scenarios 1--3 are presented in Figures S6--S8 for $n=150$, $250$, and $350$, respectively. The corresponding results for Scenarios 4--5 are presented in Figures S9--S11 for $n=150$, $250$, and $350$, respectively.
In all scenarios with missing data (Panels A--C), the proposed depth-based importance measure identifies a higher proportion of true signal variables than competing methods. RF1 and RF2 show moderate performance, while Lasso performs less favorably, often selecting irrelevant features and exhibiting greater variability. In the absence of missing data (Panels D--F), variable selection performance improves across all methods. The proposed method and the twoRF-based benchmarks achieve nearly perfect signal recovery  in Scenarios 1 and 2, while Scenario 3 remains more challenging because of its more complex covariate-outcome relationship. In Scenarios 4--5, despite the overall lower proportions of true signals identified, the proposed method  continues to demonstrate superior variable selection performance, particularly in the presence of missing data,


\begin{figure}[h]
    \centering
    \includegraphics[width=0.95\linewidth]{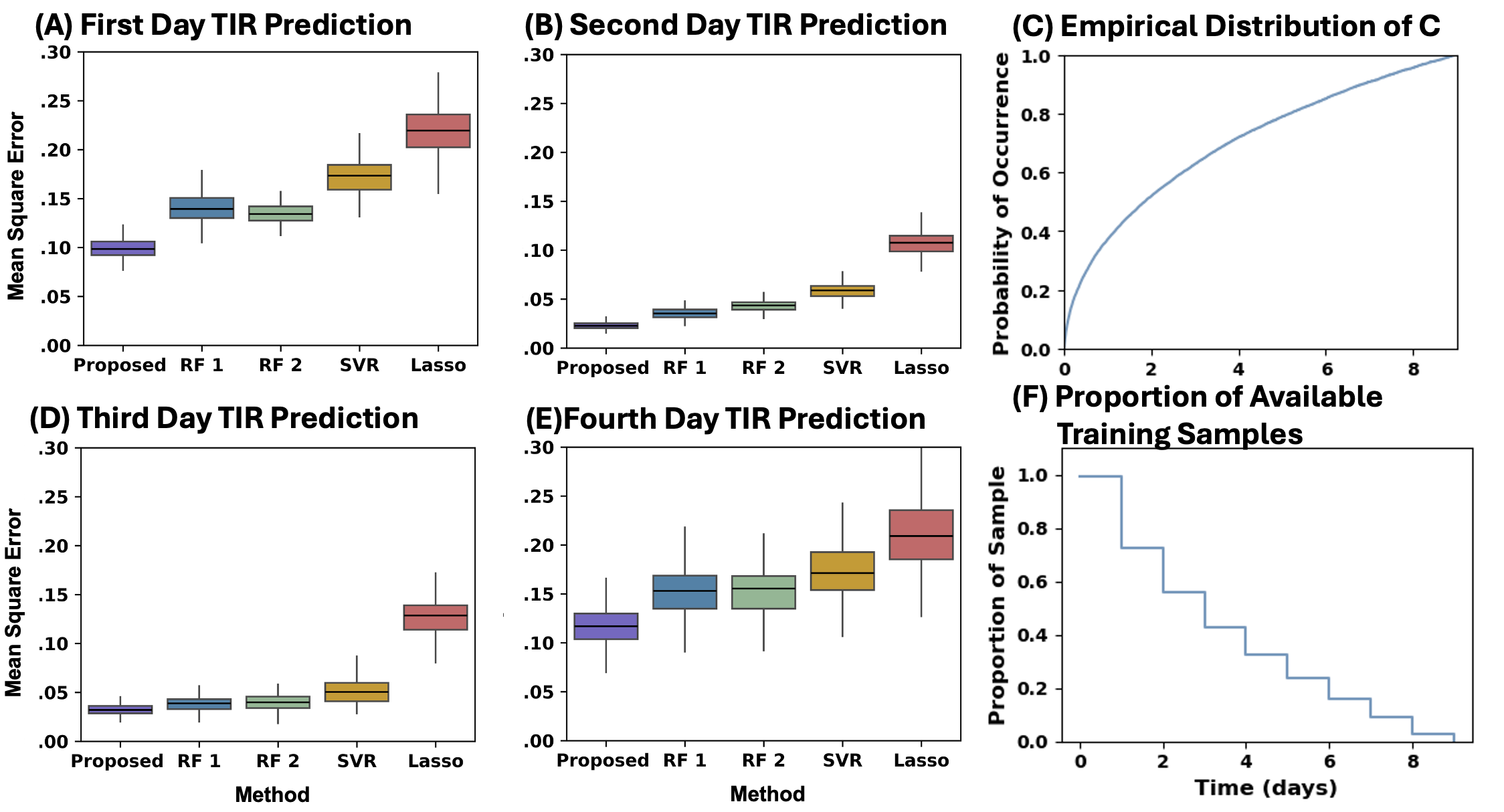}
    \caption{Mean squared error (MSE) for dynamic prediction of next-day TIR in Scenario 3 with $n=350$. (A)--(E): First to fourth-day predictions. (C) and (F): Summary plots showing the empirical distribution of CGM follow-up duration $C$ and the proportion of samples available for training over time.}
    \label{fig:MSE_dynamic}
\end{figure}

We further assess dynamic prediction performance by summarizing  the MSE for next-day TIR prediction across four consecutive days when {$n=350$}. Results for Scenario 3 are presented Figure~\ref{fig:MSE_dynamic}, while those for other scenarios provided in Figures S12--S15.
We observe that the proposed method achieves the lowest MSE at each time point. The MSE decreases from Day 1 to Day 2 as additional CGM data become available for feature extraction, resulting in improved prediction accuracy. On Days 3 and 4, the MSE increases slightly, likely due to the reduced number of subjects remaining under follow-up, as shown in Panel F. Nevertheless, the proposed method consistently outperforms RF1, RF2, SVR, and Lasso across all four days.

In summary, the proposed method exhibit superior prediction accuracy and improved variable selection performance in the presence of missing CGM data. As sample size increases, prediction error declines and the depth-based importance scores more effectively recover true signal variables. The dynamic prediction results further demonstrate the utility of incorporating recent CGM summaries to improve TIR prediction accuracy. 

\section{Real Data Application}
\label{sec:realdata}

We apply the proposed method to a combined dataset from two inpatient continuous glucose monitoring (CGM) studies: the Dexcom G6 Observational Study \citep{davis2021accuracy} and the Dexcom G6 Interventional Study \citep{spanakis2022continuous}. The observational study enrolled 91 insulin-treated adult patients with type 2 diabetes to evaluate the feasibility of Dexcom G6 CGM use in a hospital setting. The interventional study was a randomized, multi-center trial with 185 participants that assessed whether CGM-guided insulin adjustments improved glycemic outcomes compared with traditional capillary glucose monitoring. Both studies followed similar protocols and eligibility criteria, enabling data integration for pooled analysis. After excluding patients with less than 24 hours of hospital stay and those with missing baseline covariates, the final dataset comprises 233 patients.

We consider two prediction tasks: (i) 4-day TIR prediction, where the goal is to predict the proportion of time spent in the glycemic target range, 70--180 mg/dL, over the initial four days of hospitalization using baseline characteristics, and (ii) 4th-day TIR prediction, a dynamic prediction task using CGM profiles from the first three days in addition to baseline covariates to estimate TIR on day four. The first task is useful for early risk stratification at hospital admission, while the second enables updates (e.g., insulin adjustment) as more in-hospital data become available. 

Our predictor set included demographics (age, sex, race), clinical characteristics (BMI, diabetes duration, historical HbA1c), social history (alcohol, smoking, drug use), and diagnostic codes. For 4th-day TIR prediction, we also derived summary features from CGM data (e.g., daily mean and variability) over days 1--3. Summary statistics for patient baseline characteristics and CGM follow-up duration  are reported in Table S2 of the Supplementary Material.  It is shown that the patient cohort for our analysis is predominantly middle-aged, obese, and had poorly controlled long-standing diabetes.  The average time to the end of CGM  is 66.7 hours with standard deviation, 32.0 hours. This suggests that some patients do not have completely observed CGM trajectories for 4 days, due to early hospital discharges.

We split the sample into 70\% ($n=164$) training and 30\% ($n=69$) test sets, repeating this partitioning 10 times to evaluate performance stability. Within each training set, we use 4-fold cross-validation to tune hyperparameters, including the number of trees (100, 200, 500), maximum tree depth (5, 7, 10), minimum samples per split (5, 15, 30), and feature subsampling ratio for tree split (0.3, 0.5, 0.7, 1). For 4th-day TIR  prediction, we also tune the size of the rolling window used to extract CGM summaries. Test performance is evaluated using the prediction error metric described in Section~\ref{sec:Prediction-Error}, and comparisons were made against benchmark methods listed in Section~\ref{sec:benchmark}.

\begin{table}[H]
    \centering
    \caption{Average prediction error for 4-day and 4th-day TIR prediction across 10 shuffled runs. The methods compared include the proposed random forest-based method (Proposed RF), two alternative random forest models (RF1 and RF2), support vector regression (SVR), and Lasso regression (Lasso).}
    \label{tab:prediction_error}
    \begin{tabular}{l|c|c}
    \hline
    \textbf{Method} & \textbf{4-Day TIR Prediction} & \textbf{4th-Day TIR Prediction} \\
    \hline
    Proposed RF & \textbf{0.036} & \textbf{0.041} \\
    RF1 & 0.049 & 0.052 \\
    RF2 & 0.047 & 0.049 \\
    Lasso & 0.062 & 0.107 \\
    SVR & 0.053 & 0.055 \\
    \hline
    \end{tabular}
\end{table}

Table~\ref{tab:prediction_error} summarizes the average prediction error across 10 shuffled runs for different methods. The proposed method yielded the lowest error, with values of 0.036 for  4-day TIR prediction and 0.041 for 4th-day TIR prediction, outperforming all four benchmark methods.  The results illustrate the gain in prediction accuracy achieved by appropriately accounting for missing CGM readings, which commonly occurred in inpatient CGM studies.

\begin{table}[h]
    \centering
    \caption{Top five most important predictors for 4-day and 4th-day TIR prediction based on the proposed random forest model (Proposed RF), two alternative random forest approaches (RF1 and RF2), {which use depth-based importance scores and a modified permutation importance method respectively}, and Lasso regression using coefficient magnitudes. Variables are ranked in descending order of averaged importance over 10 shuffles.}
    \label{tab:variable_importance}
    \resizebox{\linewidth}{!}{%
    \begin{tabular}{l|l|l}
        \hline
        \textbf{Rank} & \textbf{Proposed RF (4-Day TIR Prediction)} & \textbf{Proposed RF (4th-Day TIR Prediction)} \\
        \hline
        1 & Observed first-day average glucose level & Observed third-day average glucose level \\
        2 & Historical HbA1c & Observed third-day glucose level standard deviation \\
        3 & BMI & Observed second-day average glucose level \\
        4 & Age & BMI \\
        5 & Duration of diabetes & Observed first-day average glucose level \\
        \hline
        \textbf{Rank} & \textbf{RF1 (4-Day TIR Prediction)} & \textbf{RF1 (4th-Day TIR Prediction)} \\
        \hline
        1 & Observed first-day average glucose level & Observed third-day average glucose level \\
        2 & Historical HbA1c & Observed second-day glucose level standard deviation \\
        3 & BMI & Observed first-day glucose level standard deviation \\
        4 & Age & Observed second-day average glucose level \\
        5 & Duration of diabetes & Observed first-day average glucose level \\
        \hline
        \textbf{Rank} & \textbf{RF2 (4-Day TIR Prediction)} & \textbf{RF2 (4th-Day TIR Prediction)} \\
        \hline
        1  & Observed first-day average glucose level & Observed third-day average glucose level \\
        2  & Historical HbA1c & Observed second-day glucose level standard deviation \\
        3  & BMI & Observed second-day average glucose level \\
        4  & Age & Observed first-day average glucose level \\
        5  & Duration of diabetes & Observed first-day glucose level standard deviation \\
        \hline
        \textbf{Rank} & \textbf{Lasso (4-Day TIR Prediction)} & \textbf{Lasso Regression (4th-Day TIR Prediction)} \\
        \hline
        1  & Gender & Diagnosis of gastrointestinal disorder \\
        2  & Diagnosis of gastrointestinal disorder & Diagnosis of renal disorder \\
        3  & Diagnosis of pulmonary disorder & Smoking history \\
        4  & Drug use & Diagnosis of pulmonary disorder \\
        5  & Diagnosis of renal disorder & Drug use \\
        \hline
    \end{tabular}%
    }
\end{table}

Table~\ref{tab:variable_importance} lists the top five predictors ranked by the proposed variable importance measure or coefficient magnitude. Note that RF-based methods yield highly consistent ranking of variable importance. For 4-day TIR prediction, baseline glucose averages and baseline HbA1c (a long-term  glycemic control metrics) rank highest, followed by BMI, age, and diabetes duration. 
For 4th-day TIR prediction, more recent dynamic glucose metrics, including the mean and variability from Day 3, emerge as  important predictors of next-day TIR. 
This finding suggests that recent CGM trajectory history carries substantial prognostic information for short-term TIR prediction.
In contrast, Lasso regression tends to rank  the glycemia-related baseline demographic and clinical characteristics higher  than the glycemic measures themselves. The discrepancy may result from the more restrictive predictor-outcome relationship imposed by Lasso regression. 

\begin{figure}[H]
    \centering
    \includegraphics[width=0.8\textwidth]{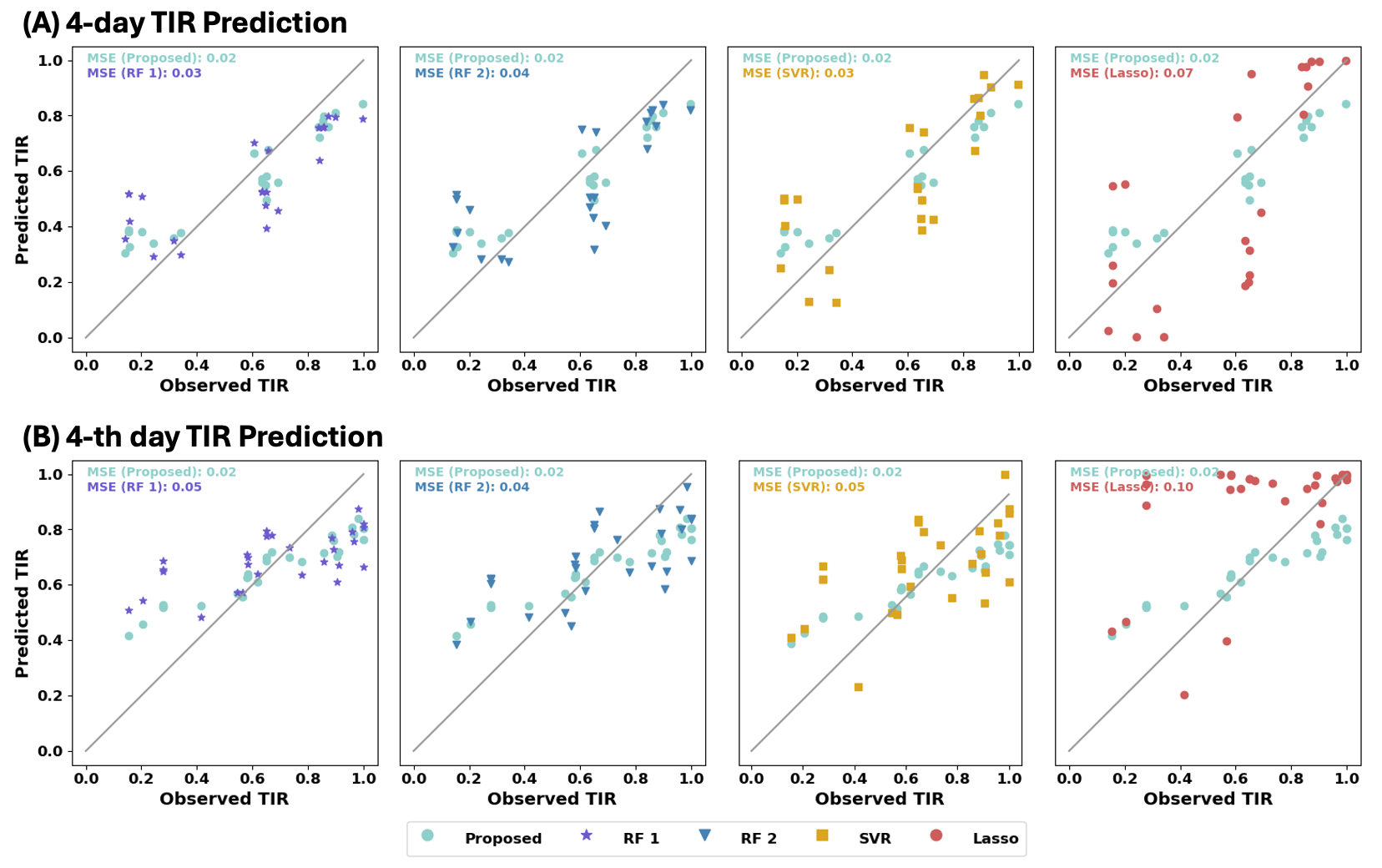}
    \caption{Observed vs. predicted TIR for (A) 4-day and (B) 4th-day prediction. Each point represents {a patient with at least 4 days of CGM follow-up and  at least 95\% CGM readings  observed}. The diagonal reference line represents perfect agreement between predicted and observed TIR. Mean squared error (MSE) values are reported for each method, including the proposed method (Proposed), two random forest approaches (RF1 and RF2), and support vector regression (SVR), and Lasso regression (Lasso).}
    \label{fig:prediction_realdata}
\end{figure}

Figure~\ref{fig:prediction_realdata} displays observed versus predicted TIR for each method in an oracle group consisting of {patients with more than 4 days of CGM follow-up (i.e., $C_i>4$ days) and less than 5\% missing CGM readings}.  For this patient group,
the observed TIR is expected to closely approximate the  true TIR because of the low rate of intermittent missing and the absence of monotone missing. We observe that the proposed method achieve the best agreement between the observed and predicted TIRs, as reflected by the close clustering of points around the diagonal reference line. In contrast, Lasso regression shows the  largest departure from the diagonal, possibly due to its limited flexibility in capturing nonlinear predictor-outcome relationships, leading to less accurate predictions.

\begin{figure}[H]
    \centering
    \includegraphics[width=\linewidth]{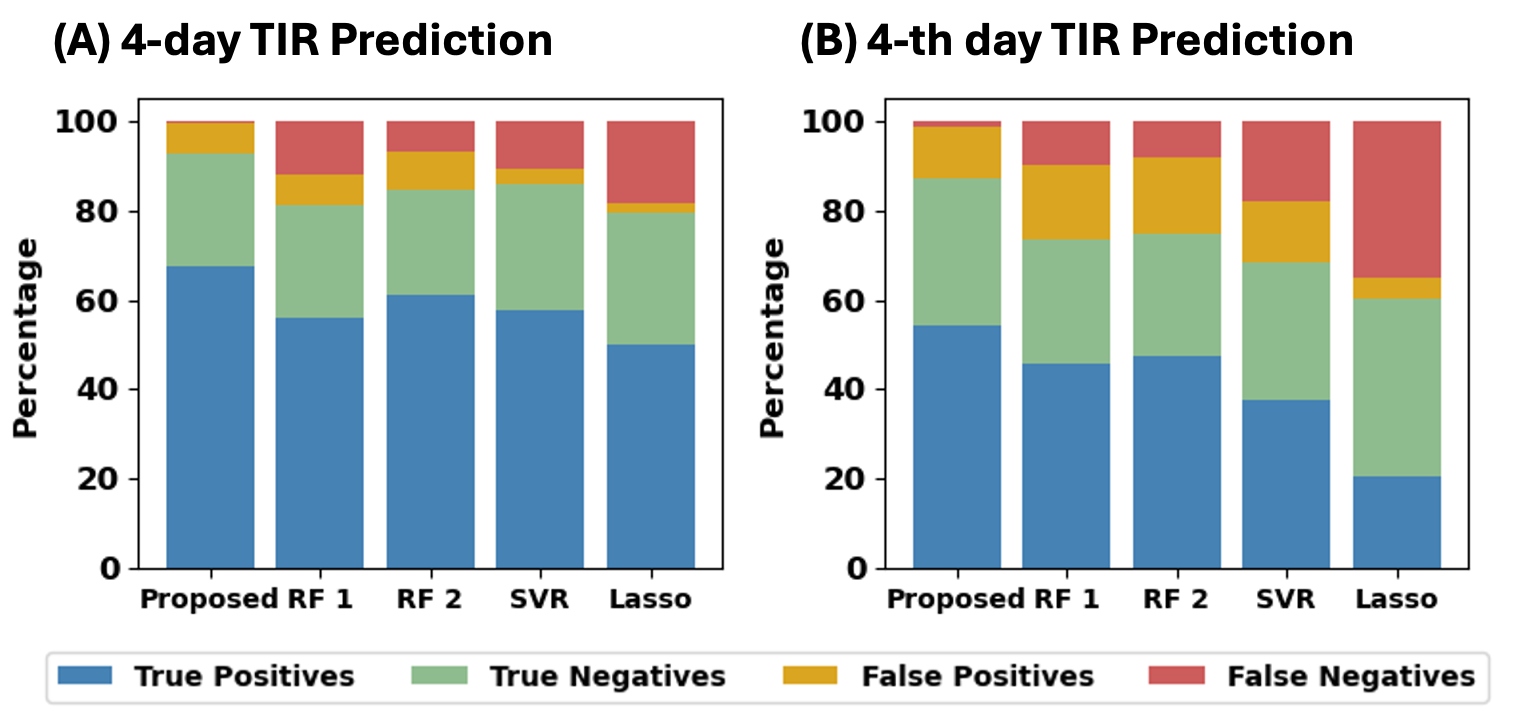}
    \caption{Risk/status classification based on predicted TIR: (A) classification based on 4-day TIR and (B) classification based on 4th-day TIR. Positive: TIR $\leq$ 70\%(inadequate  glycemic control); Negative: TIR $>$ 70\%(satisfactory glycemic control).}
    \label{fig:binaryprediction_realdata}
\end{figure}

{Based on the oracle patient group}, we further evaluate the performance of TIR-based risk/status classification. Specifically, patients are classified into two categories: {\bf Positive}, defined as TIR $\leq$ 70\%, indicating suboptimal glycemic control and a potential need for additional clinical attention; {\bf Negative}, defined as TIR $>$ 70\%, representing satisfactory glycemic control. As shown in Figure~\ref{fig:binaryprediction_realdata}, the proposed method achieves the highest overall classification accuracy while maintaining a low false-positive rate (6.8\% for 4-day TIR prediction and 11.6\% for 4th-day TIR prediction).
Although Lasso regression yields the lowest false positive rate, it has markedly higher false negative rates (18.3\% and 35.0\%, respectively), indicating that {a considerable proportion of patients with inadequate control and requiring extra attention were incorrectly classified as satisfactory glycemic control. }

Overall, this real example demonstrates the importance of addressing missing CGM readings in TIR analysis of inpatient CGM studies. The proposed method demonstrates strong practical utility for mitigating bias from  missing CGM data and improving the accuracy of both TIR prediction and subsequent risk/status classification.


\section{Remarks}
\label{sec:remarks}

In this work, we developed a random-forest-based framework for TIR prediction that explicitly accounts  for incomplete CGM trajectories while retaining the flexibility to accommodate complex prediction mechanisms. Our numerical studies provide strong support for the practical utility of the proposed method. Although motivated by challenges arising from inpatient CGM studies,  the proposed framework can be readily adapted or extended to other types of biomedical time-series data, such as  cardiac telemetry and continuous temperature monitoring. 
The proposed method also enables an computationally efficient implementation, which is available on GitHub at \url{https://github.com/qyxxx/RFTIR}.  We plan to provide future updates, including a user-friendly Shiny app, through the same repository.


\section*{Acknowledgements}
The proposed research has been sponsored by the funding from the National Institutes of Health (Grant No.: R01DK136023).

\section*{Data Availability Statement}
The data that support the findings in this paper are available from the corresponding author upon reasonable request. Depending on the nature of the request, a Data Sharing Agreement may be required to ensure that resources are in place for the protection of confidentiality.

\bibliographystyle{plainnat}
\bibliography{refs}

\clearpage
\appendix
\renewcommand{\thefigure}{S\arabic{figure}}
\renewcommand{\thetable}{S\arabic{table}}
\renewcommand{\theHfigure}{S\arabic{figure}}
\renewcommand{\theHtable}{S\arabic{table}}
\setcounter{figure}{0}
\setcounter{table}{0}
\section*{Supplementary Materials}

\section{Additional Simulation Results}

\subsection*{MSE Results Across Sample Sizes}
Figures S1--S5 display mean squared error (MSE) comparisons across scenarios and sample sizes ($n=150$, $250$, and $350$). As expected, predictive performance improves as sample size increases. In all scenarios with missing data, the proposed method achieves the lowest MSE, highlighting its robustness to data incompleteness. When data are complete, performance gaps across methods narrow, yet the proposed method generally remains competitive or superior, particularly in complex or nonlinear settings.

\begin{figure}[!htbp]
    \centering
    \includegraphics[width=0.9\textwidth]{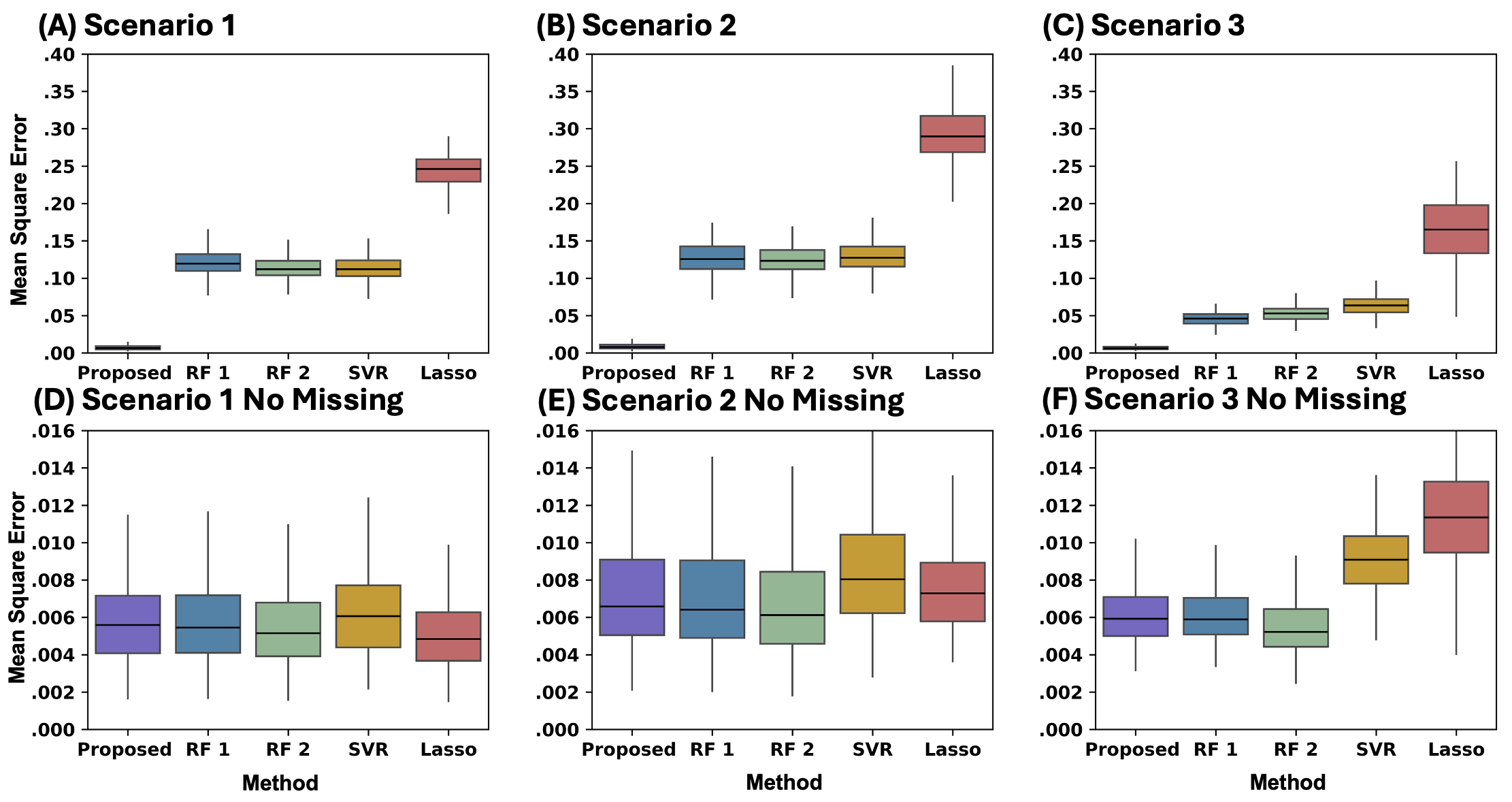}
     \caption{Box plots of mean squared error (MSE) with $n=150$ across Scenarios 1--3 before and after imposing missingness on the CGM data. Panels (A)--(C): Scenarios with missing data; (D)--(F): Scenarios with complete CGM data. Methods compared include the proposed approach, two random forest variants (RF1, RF2), support vector regression (SVR), and Lasso regression (Lasso).}
\end{figure}

\begin{figure}
    \centering
    \includegraphics[width=0.9\textwidth]{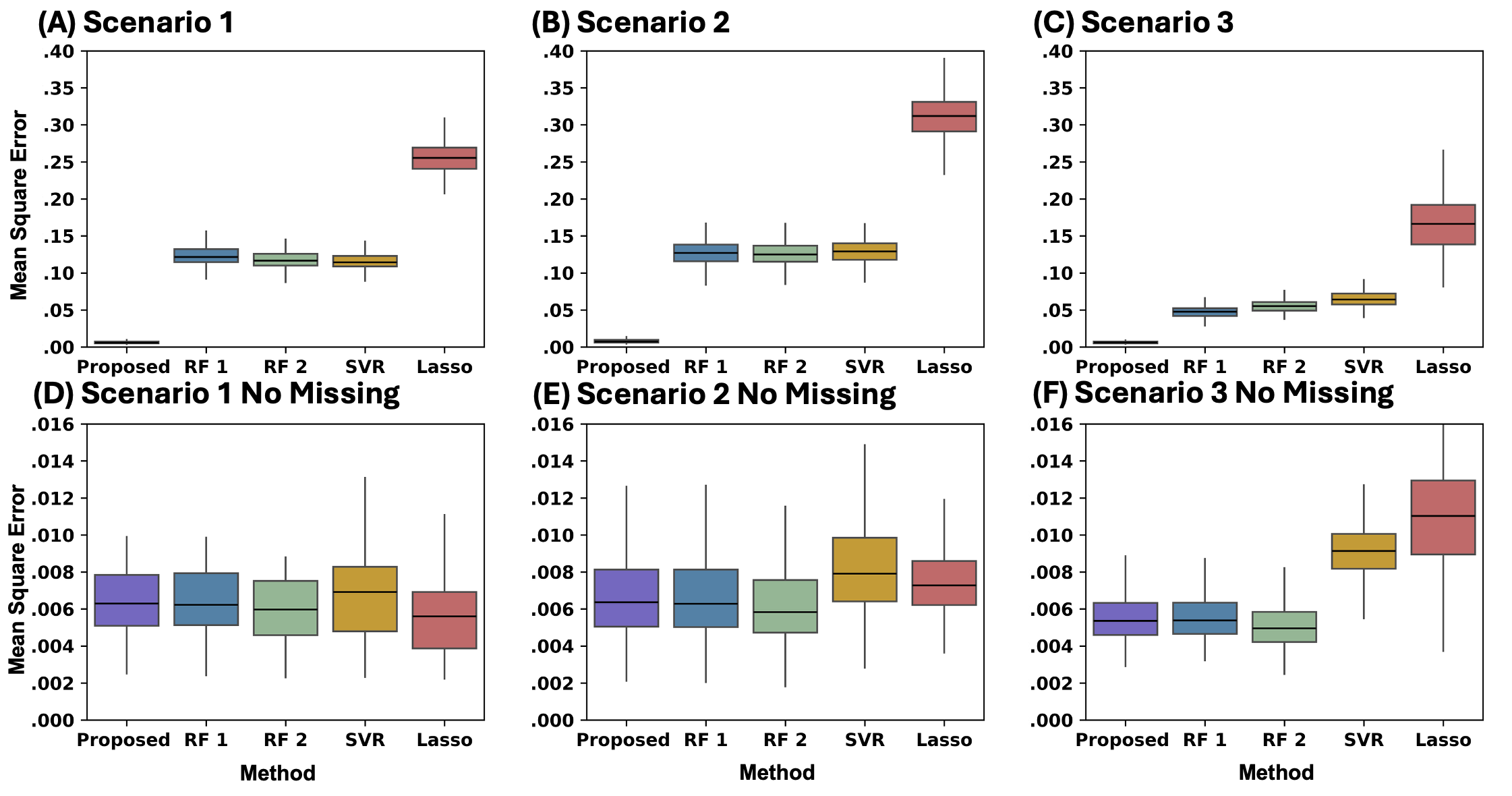}
     \caption{Box plots of mean squared error (MSE) with $n=250$ across Scenarios 1--3 before and after imposing missingness on the CGM data. Panels (A)--(C): Scenarios with missing data; (D)--(F): Scenarios with complete CGM data. Methods compared include the proposed approach, two random forest variants (RF1, RF2), support vector regression (SVR), and Lasso regression (Lasso).}
\end{figure}

\begin{figure}
    \centering
    \includegraphics[width=0.9\textwidth]{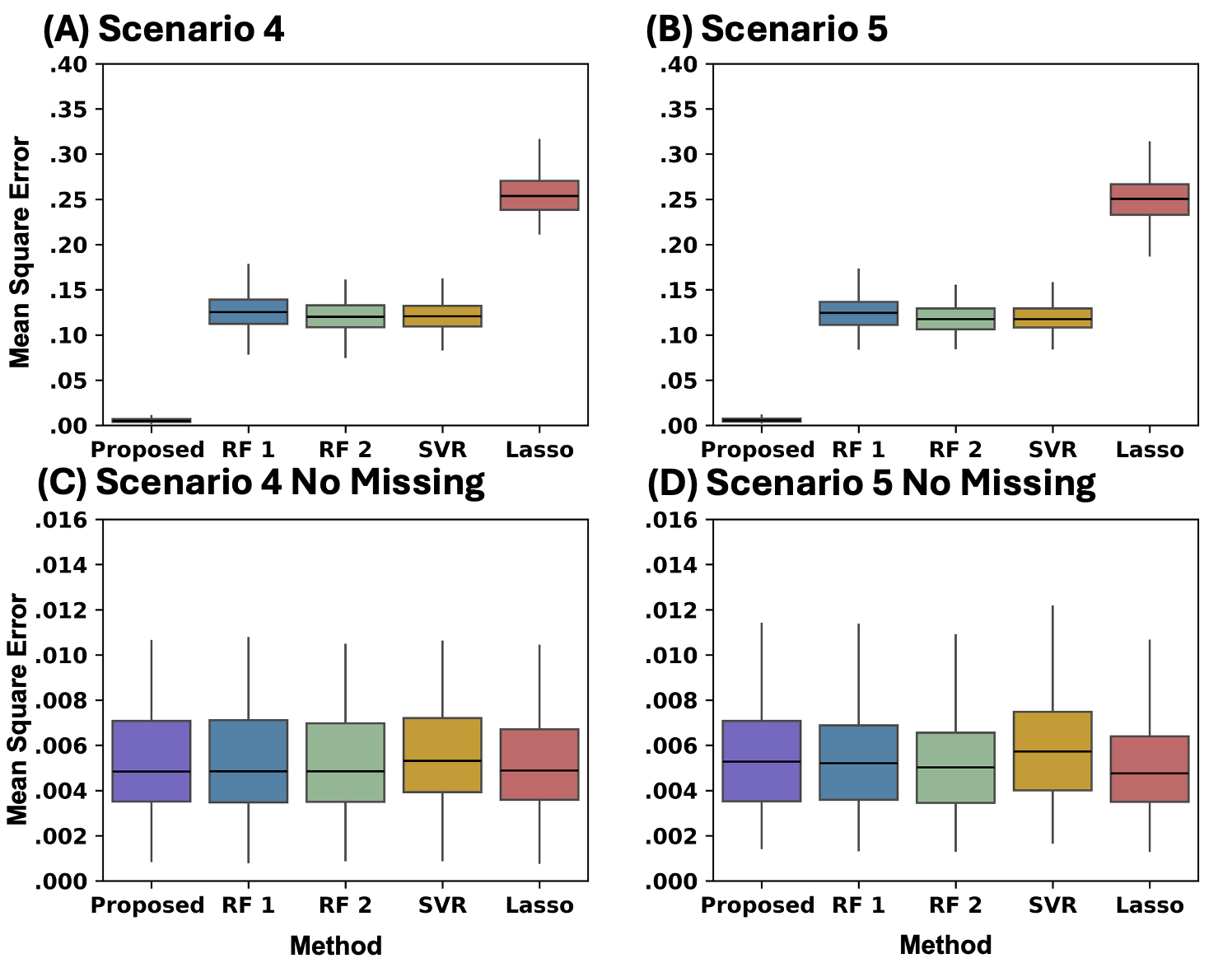}
     \caption{Box plots of mean squared error (MSE) with $n=150$ across Scenarios 4--5 before and after imposing missingness on the CGM data. Panels (A)--(B): Scenarios with missing data; (C)--(D): Scenarios with complete CGM data. Methods compared include the proposed approach, two random forest variants (RF1, RF2), support vector regression (SVR), and Lasso regression (Lasso).}
\end{figure}

\begin{figure}
    \centering
    \includegraphics[width=0.9\textwidth]{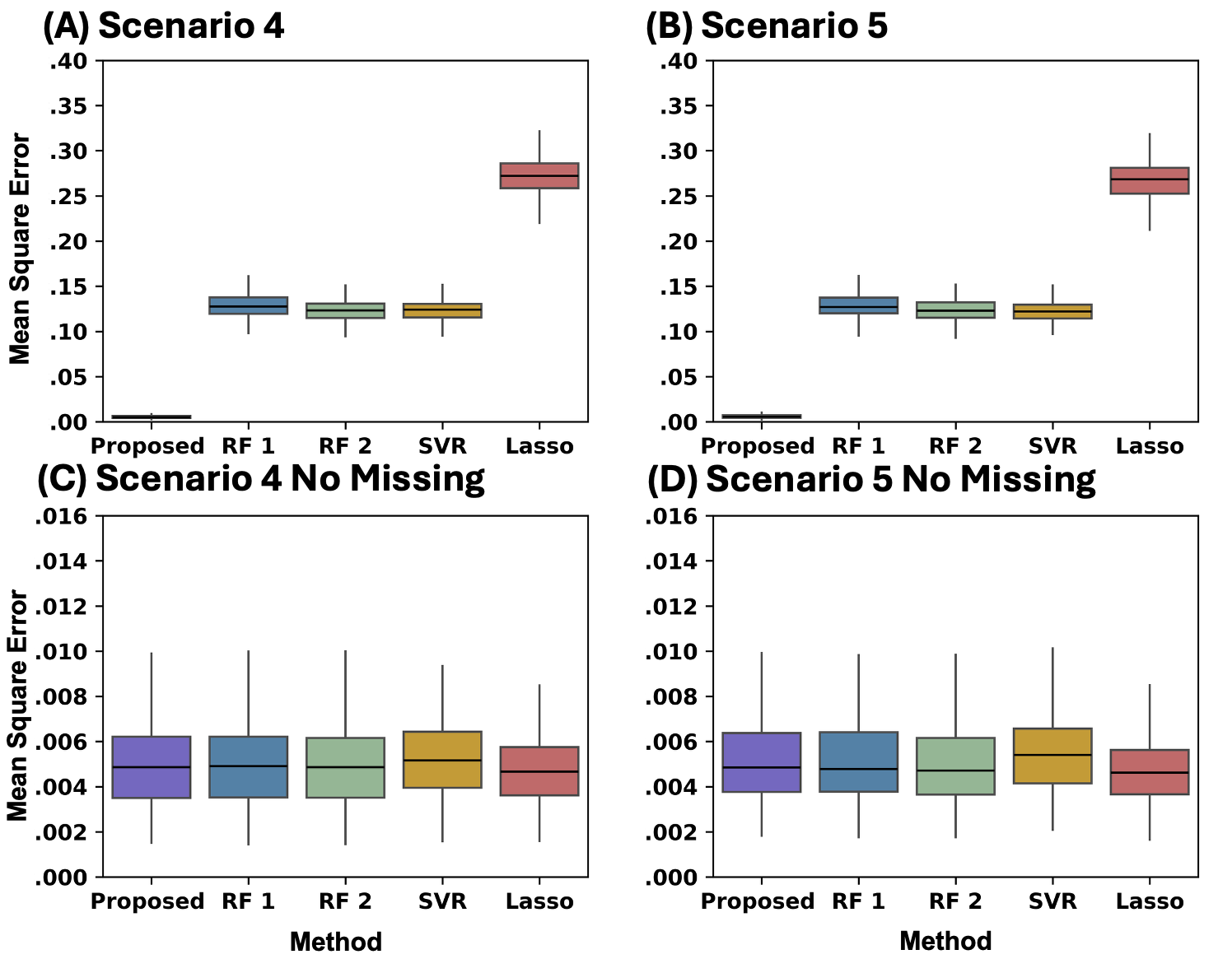}
     \caption{Box plots of mean squared error (MSE) with $n=250$ across Scenarios 4--5 before and after imposing missingness on the CGM data. Panels (A)--(B): Scenarios with missing data; (C)--(D): Scenarios with complete CGM data. Methods compared include the proposed approach, two random forest variants (RF1, RF2), support vector regression (SVR), and Lasso regression (Lasso).}
\end{figure}

\begin{figure}
    \centering
    \includegraphics[width=0.9\textwidth]{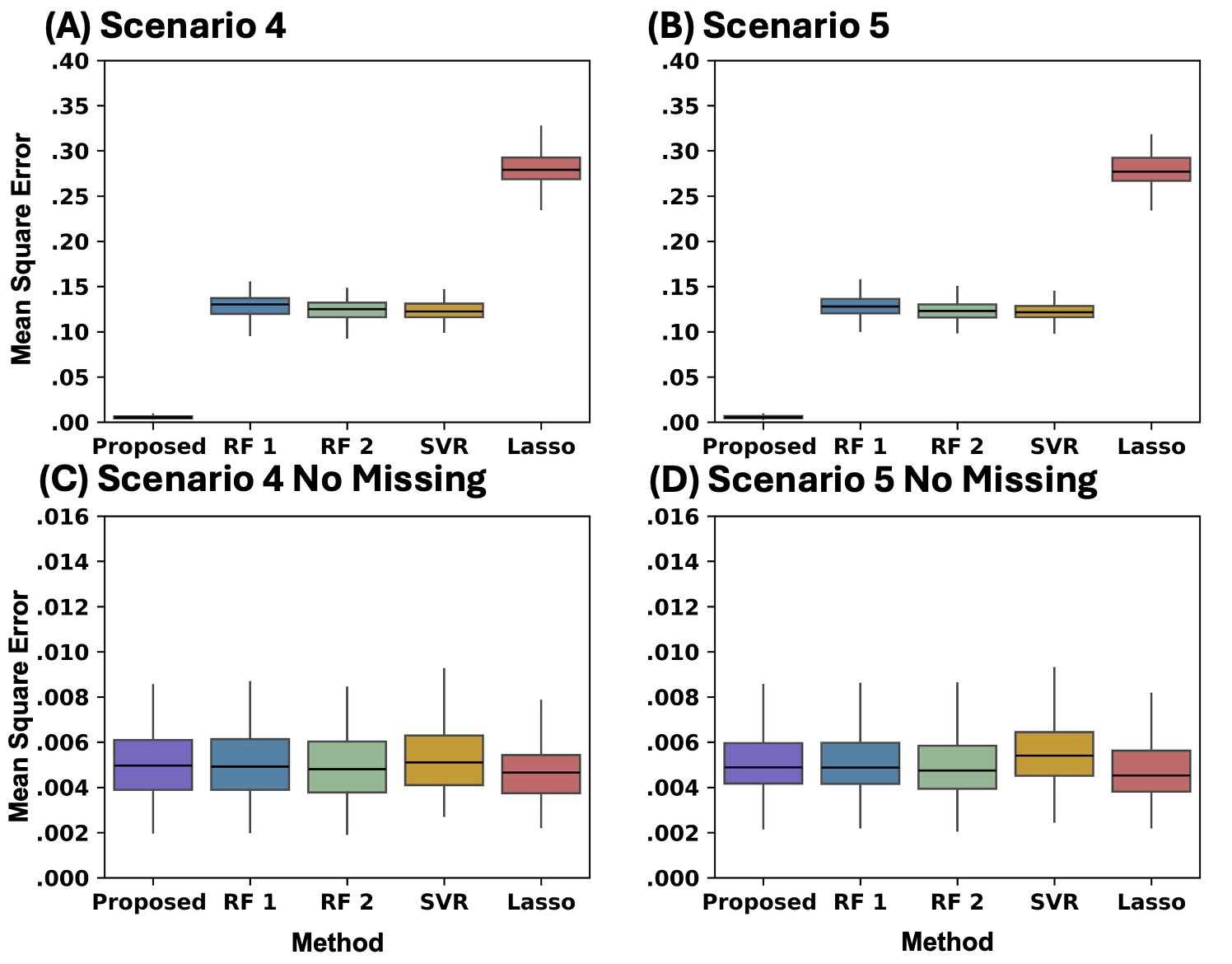}
     \caption{Box plots of mean squared error (MSE) with $n=350$ across Scenarios 4--5 before and after imposing missingness on the CGM data. Panels (A)--(B): Scenarios with missing data; (C)--(D): Scenarios with complete CGM data. Methods compared include the proposed approach, two random forest variants (RF1, RF2), support vector regression (SVR), and Lasso regression (Lasso).}
\end{figure}

\subsection*{Results on Variable Selection Performance}
Figures~S6--S10 present results on variable selection performance, measured by the proportions of true signal variables among 
the top 10 variables identified as most  important by the proposed method, RF1, RF2, and Lasso.

In all scenarios with missing data (Panels A--C), the proposed depth-based importance measure identifies a higher proportion of true signal variables than competing methods. RF1 and RF2 show moderate performance, while Lasso performs less favorably, often selecting irrelevant features and exhibiting greater variability. In the absence of missing data (Panels D--F), variable selection performance improves across all methods. The proposed method and the twoRF-based benchmarks achieve nearly signal recovery  in Scenarios 1 and 2, while Scenario 3 remains more challenging because of its more complex covariate-outcome relationship. In Scenarios 4--5, despite the overall lower proportions of true signals identified, the proposed method  continues to demonstrate superior variable selection performance, particularly in the presence of missing data,

Although the proposed method shows better variable selection performance relative to benchmark models in Scenario~4 (see Figure~S9), the overall recovery rate of true signals remains moderate. This is due to the underlying AR(1) structure in the predictor set, where many variables are strongly correlated with true signals. For example, variables such as \(x_2\), \(x_{10}\), and \(x_{20}\) are close proxies for true predictors \(x_1\), \(x_{11}\), and \(x_{21}\), respectively. Consequently, the variable selection algorithm sometimes selects these correlated proxies over the true signal variables, lowering the proportion of correctly identified signals among the top 10 ranks.

To better illustrate this phenomenon, Table~S1 summarizes the top 20 most frequently selected variables across simulation replicates. As expected, most true signal variables (e.g., \(x_1\), \(x_{11}\), \(x_{21}\), \(x_{31}\), \(x_{70}\), \(x_{80}\), \(x_{90}\), \(x_{100}\)) appear with high frequency. Several non-signal variables (e.g., \(x_{20}\), \(x_{10}\), \(x_{30}\), \(x_{91}\))  also appear frequently, likely because they serve as correlated proxies for the true signal variables. This pattern reflects the impact of predictor correlation on variable importance ranking.

Despite this limitation in variable selection resolution, the proposed method maintains strong predictive performance, as shown in Figures~S3--S5. This finding illustrates the robustness of the proposed framework in capturing the underlying predictive structure even when precise recovery of individual signal variables is challenging.

\begin{figure}
    \centering
    \includegraphics[width=0.9\textwidth]{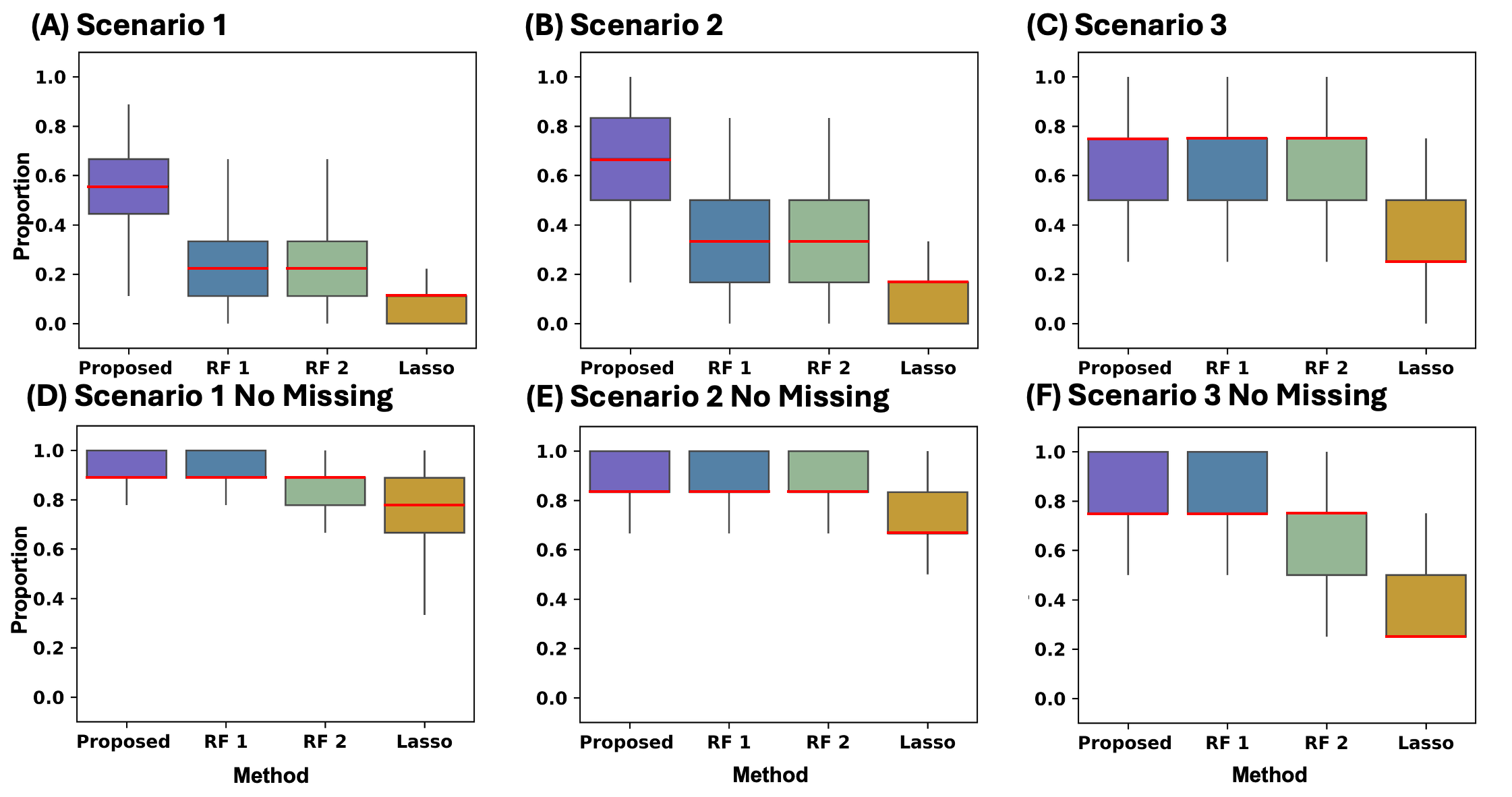}
    \caption{Proportions of true signal variables among 
the top 10 variables identified as most  important by the proposed method, RF1, RF2, and Lasso with $n=150$. Top row: Scenarios 1--3 with missing data. Bottom: Scenarios 1--3 with complete data.}
\end{figure}

\begin{figure}
    \centering
    \includegraphics[width=0.9\textwidth]{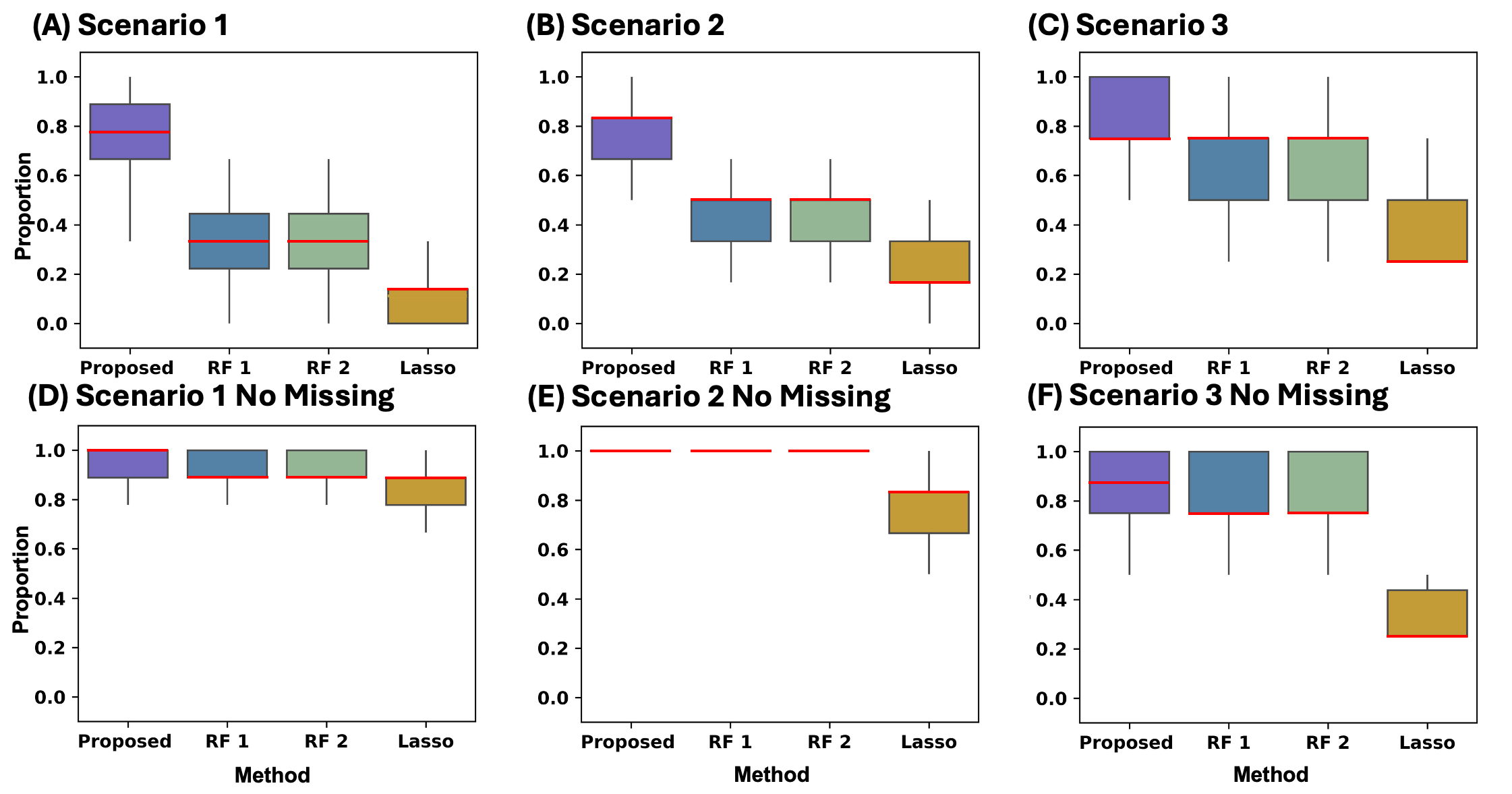}
    \caption{Proportions of true signal variables among 
the top 10 variables identified as most  important by the proposed method, RF1, RF2, and Lasso with $n=250$. Top row: Scenarios 1--3 with missing data. Bottom: Scenarios 1--3 with complete data.}
\end{figure}

\begin{figure}
    \centering
    \includegraphics[width=0.9\textwidth]{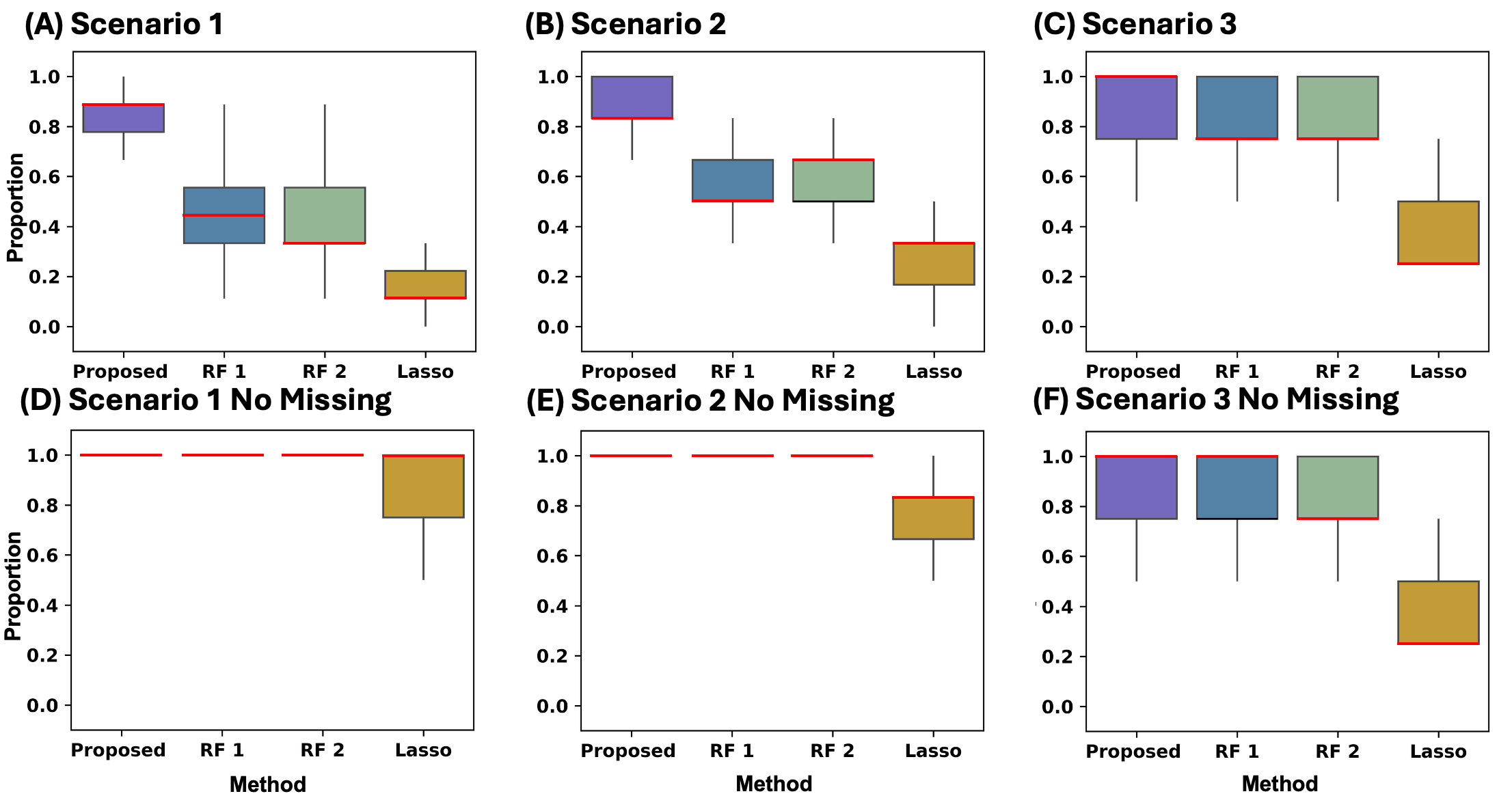}
    \caption{Proportions of true signal variables among 
the top 10 variables identified as most  important by the proposed method, RF1, RF2, and Lasso with $n=350$. Top row: Scenarios 1--3 with missing data. Bottom: Scenarios 1--3 with complete data.}
\end{figure}

\begin{figure}
    \centering
    \includegraphics[width=0.9\textwidth]{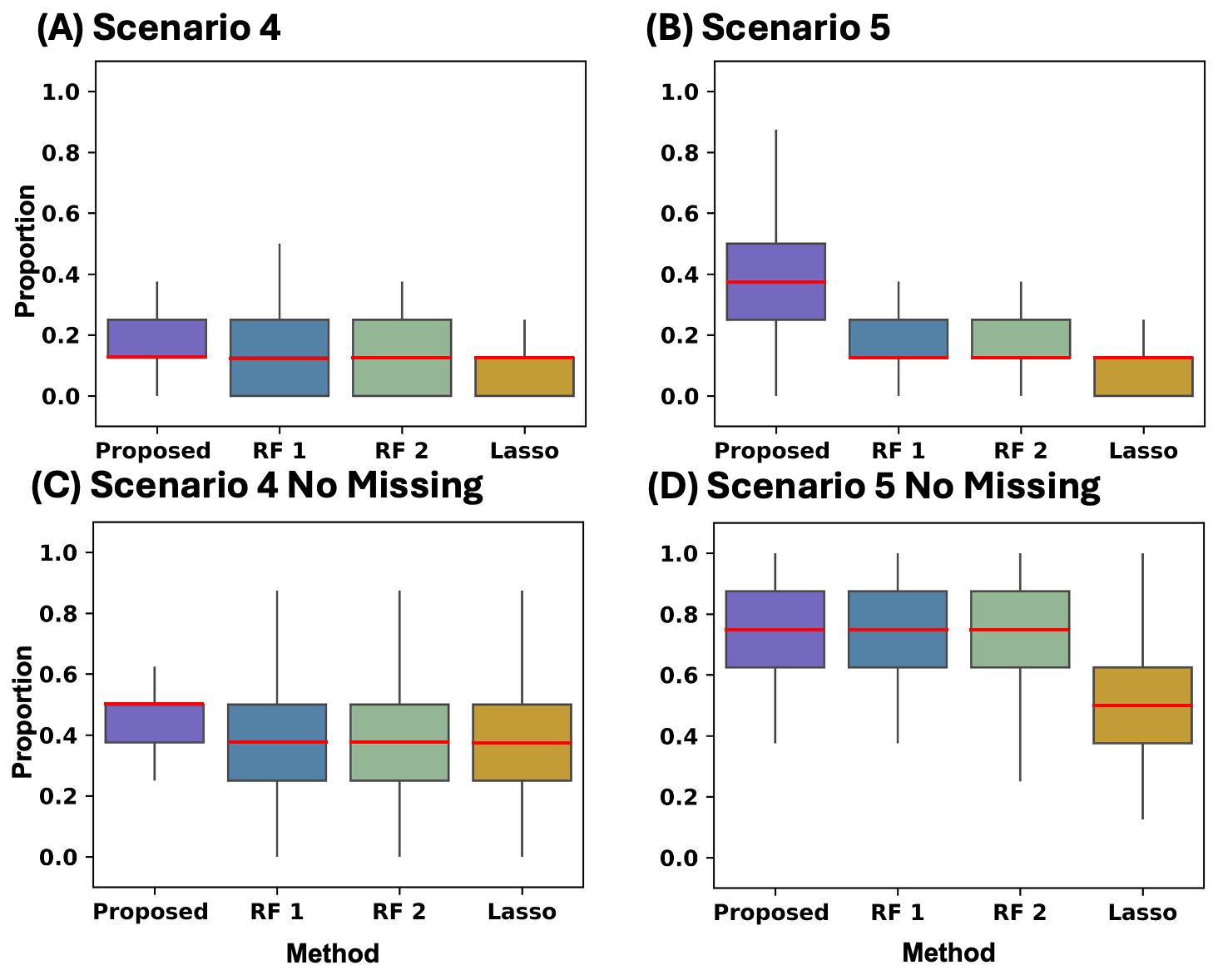}
    \caption{Proportions of true signal variables among 
the top 10 variables identified as most  important by the proposed method, RF1, RF2, and Lasso with $n=150$. Top row: Scenarios 4--5 with missing data. Bottom: Scenarios 4--5 with complete data.}
\end{figure}

\begin{figure}
    \centering
    \includegraphics[width=0.9\textwidth]{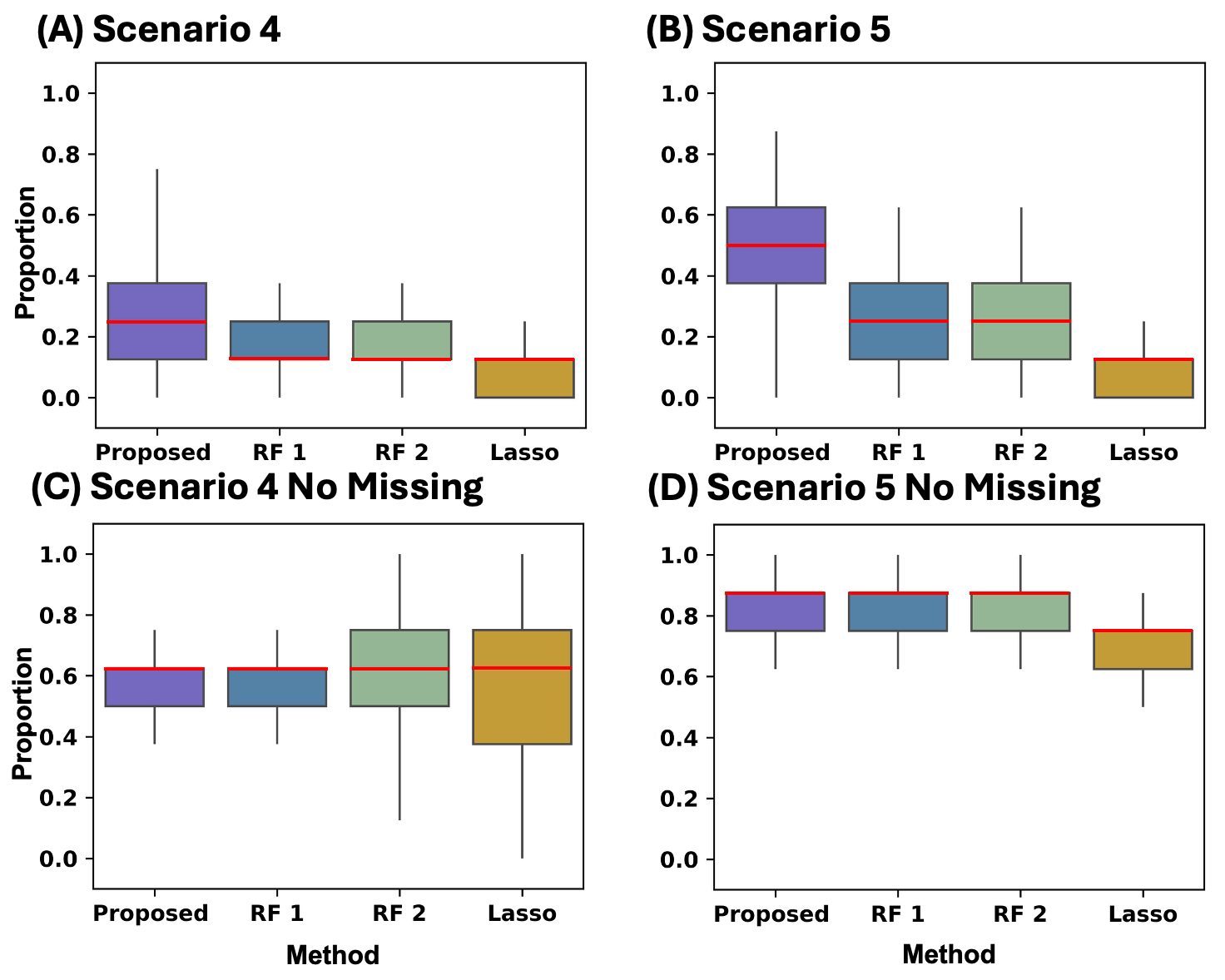}
    \caption{Proportions of true signal variables among 
the top 10 variables identified as most  important by the proposed method, RF1, RF2, and Lasso with $n=250$. Top row: Scenarios 4--5 with missing data. Bottom: Scenarios 4--5 with complete data.}
\end{figure}

\begin{figure}
    \centering
    \includegraphics[width=0.9\textwidth]{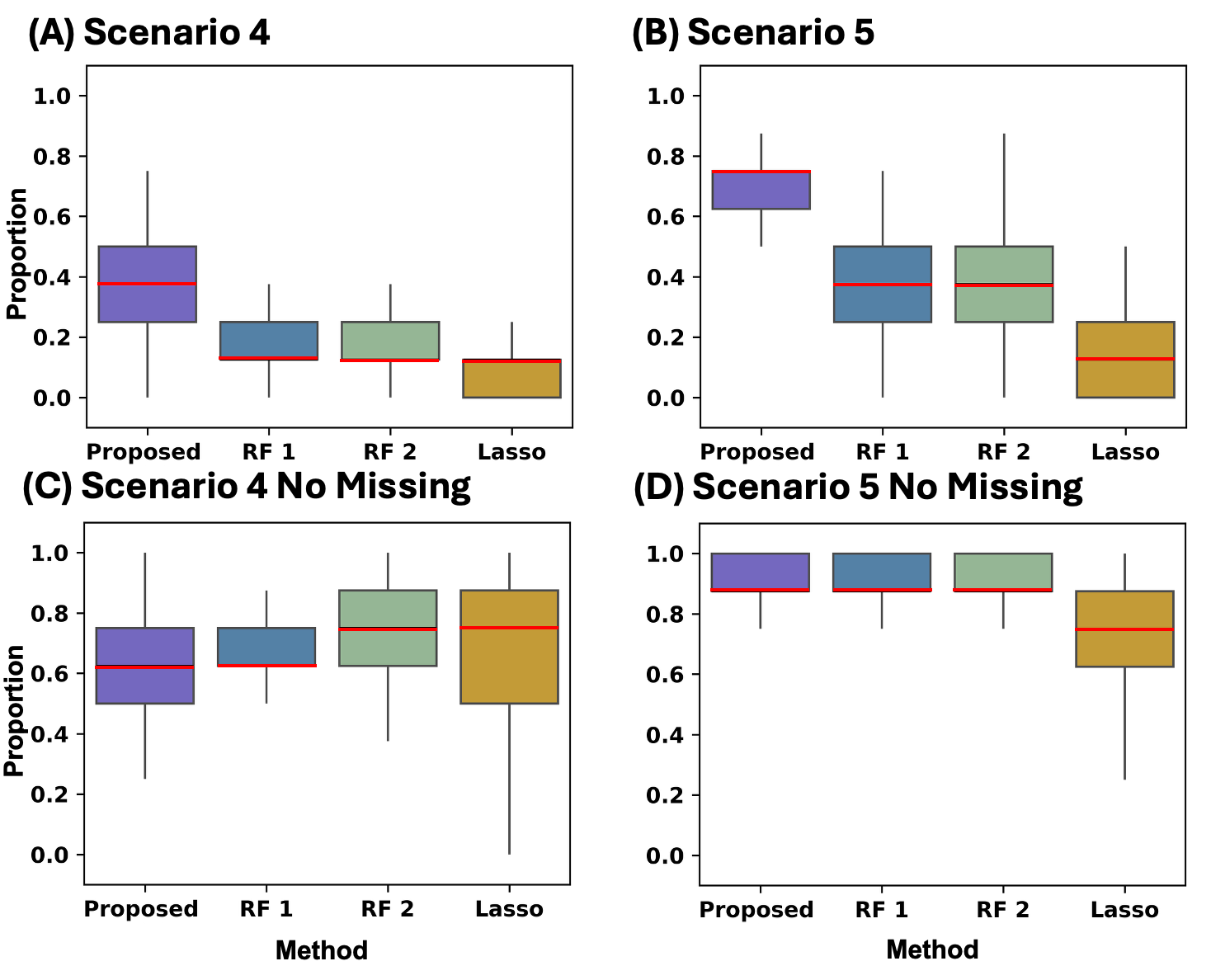}
    \caption{Proportions of true signal variables among 
the top 10 variables identified as most  important by the proposed method, RF1, RF2, and Lasso with $n=350$. Top row: Scenarios 4--5 with missing data. Bottom: Scenarios 4--5 with complete data.}
\end{figure}

\begin{table}
\centering
\caption{Top 20 most frequently selected variables in Scenario~4. Variables are ranked according to the proportion of simulation replicates in which they appear among the top 10 variables.}
\label{tab:top20_vars_scenario4}
\begin{tabular}{c|c|c}
\hline
\textbf{Rank} & \textbf{Variable} & \textbf{Selection Frequency (\%)} \\
\hline
1  & \(x_{21}\)   & 46.3 \\
2  & \(x_1\)      & 46.2 \\
3  & \(x_{11}\)   & 43.4 \\
4  & \(x_{70}\)   & 42.1 \\
5  & \(x_{90}\)   & 41.6 \\
6  & \(x_{31}\)   & 41.4 \\
7  & \(x_{100}\)  & 41.3 \\
8  & \(x_{80}\)   & 36.1 \\
9  & \(x_{20}\)   & 26.4 \\
10 & \(x_{54}\)   & 24.6 \\
11 & \(x_{18}\)   & 23.4 \\
12 & \(x_{91}\)   & 23.2\\
13 & \(x_{79}\)   & 22.7 \\
14 & \(x_{30}\)   & 22.6 \\
15 & \(x_{10}\)   & 22.6 \\
16 & \(x_{40}\)   & 22.5 \\
17 & \(x_{28}\)   & 22.3 \\
18 & \(x_{23}\)   & 21.6 \\
19 & \(x_{22}\)   & 21.5 \\
20 & \(x_{71}\)   & 21.2 \\
\hline
\end{tabular}
\end{table}

\subsection*{Results on Dynamic Prediction}
Figures S12--S15 present the MSE for next-day TIR prediction across four consecutive days when {$n=350$} in Scenarios 1, 2, 4, and 5.
In general, the performance of the dynamic prediction improves on Day 2 due to increased availability of historical CGM summaries, and then slightly declines in later days as the number of subjects with long follow-up decreases. 
These observations are consistent with  the findings in the main text and confirm that incorporating daily-updated CGM summaries enhances predictive accuracy. As shown, the proposed method consistently yields lower MSE across prediction days and across various simulation scenarios.


\begin{figure}
    \centering
    \includegraphics[width=0.95\textwidth]{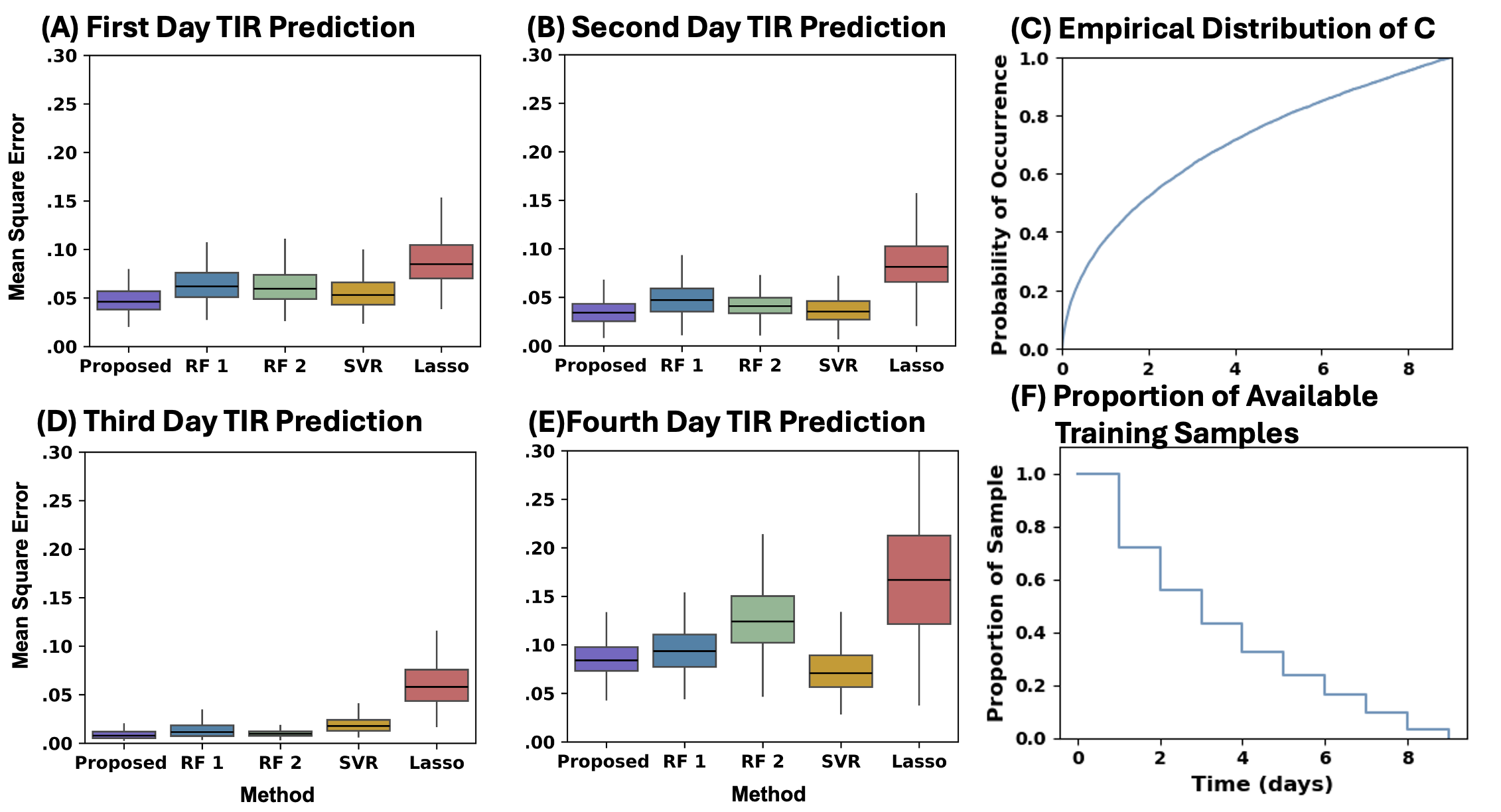}
    \caption{Mean squared error (MSE) for dynamic prediction of next-day TIR in Scenario 1 with $n=350$. (A)--(E): First to fourth-day predictions. (C) and (F): Summary plots showing the empirical distribution of CGM follow-up duration $C$ and the proportion of samples available for training over time.}
\end{figure}

\begin{figure}
    \centering
    \includegraphics[width=0.95\textwidth]{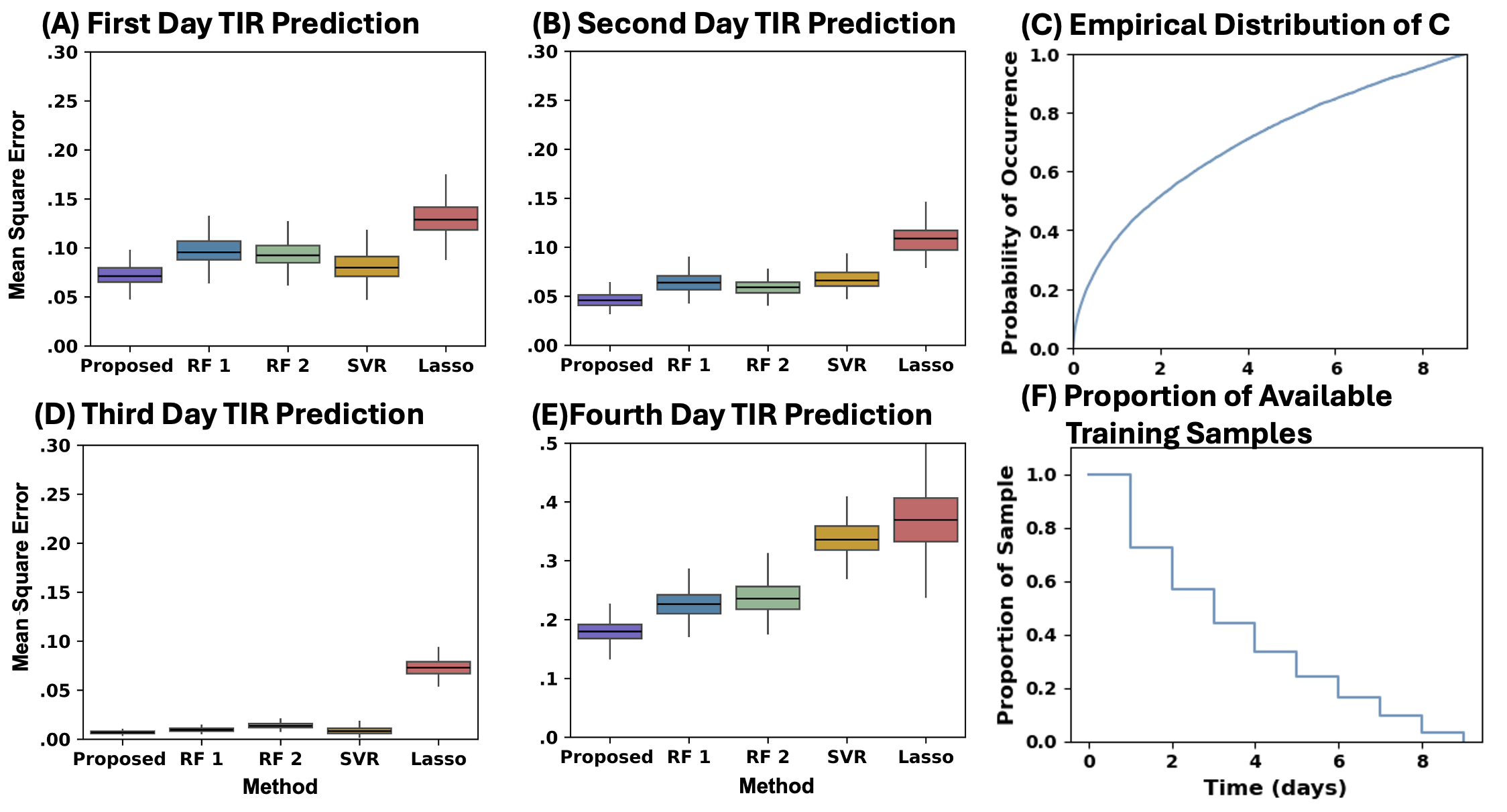}
    \caption{Mean squared error (MSE) for dynamic prediction of next-day TIR in Scenario 2 with $n=350$. (A)--(E): First to fourth-day predictions. (C) and (F): Summary plots showing the empirical distribution of CGM follow-up duration $C$ and the proportion of samples available for training over time.}
\end{figure}

\begin{figure}
    \centering
    \includegraphics[width=0.95\textwidth]{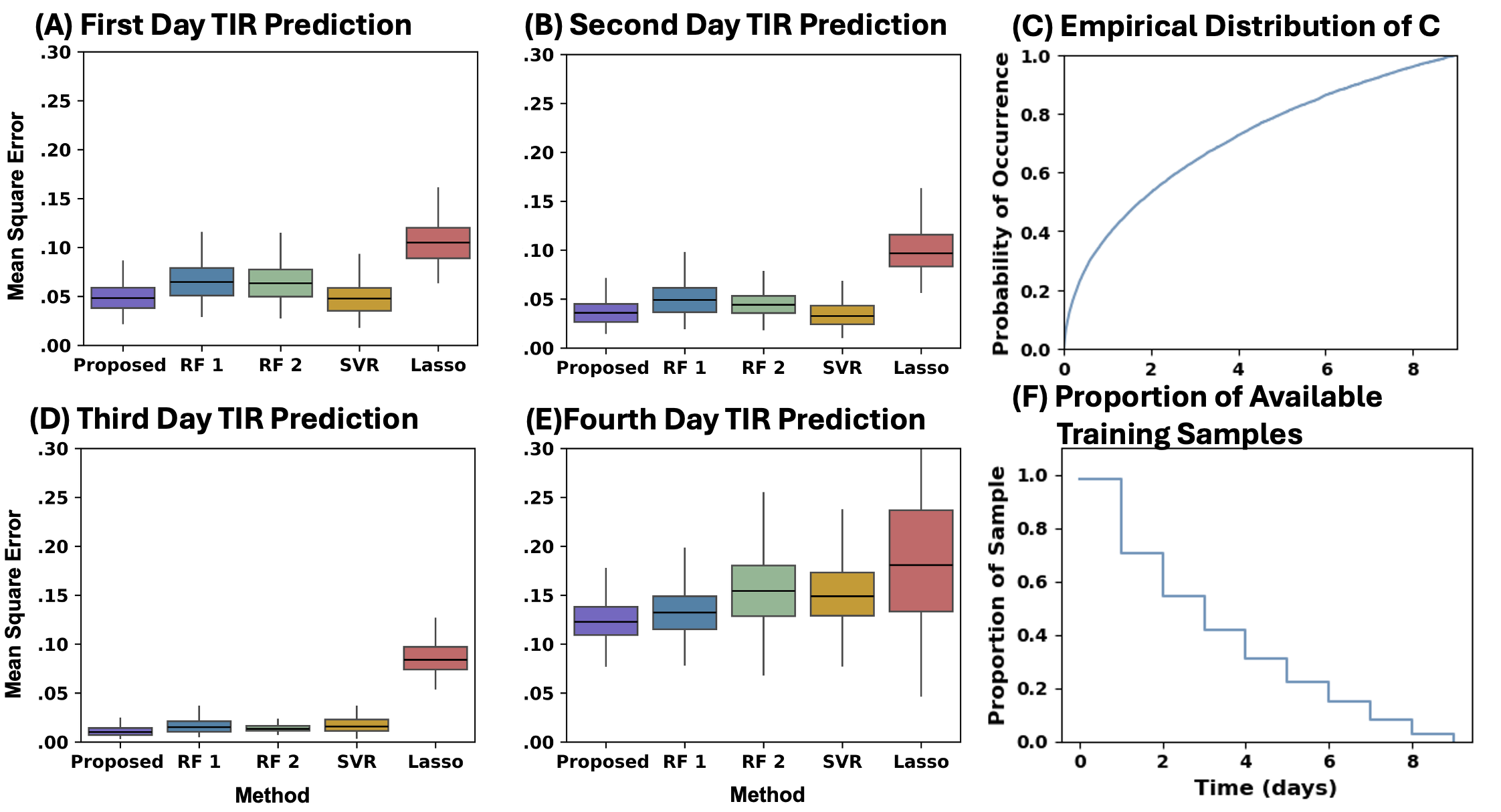}
    \caption{Mean squared error (MSE) for dynamic prediction of next-day TIR in Scenario 4 with $n=350$. (A)--(E): First to fourth-day predictions. (C) and (F): Summary plots showing the empirical distribution of CGM follow-up duration $C$ and the proportion of samples available for training over time.}
\end{figure}

\begin{figure}
    \centering
    \includegraphics[width=0.95\textwidth]{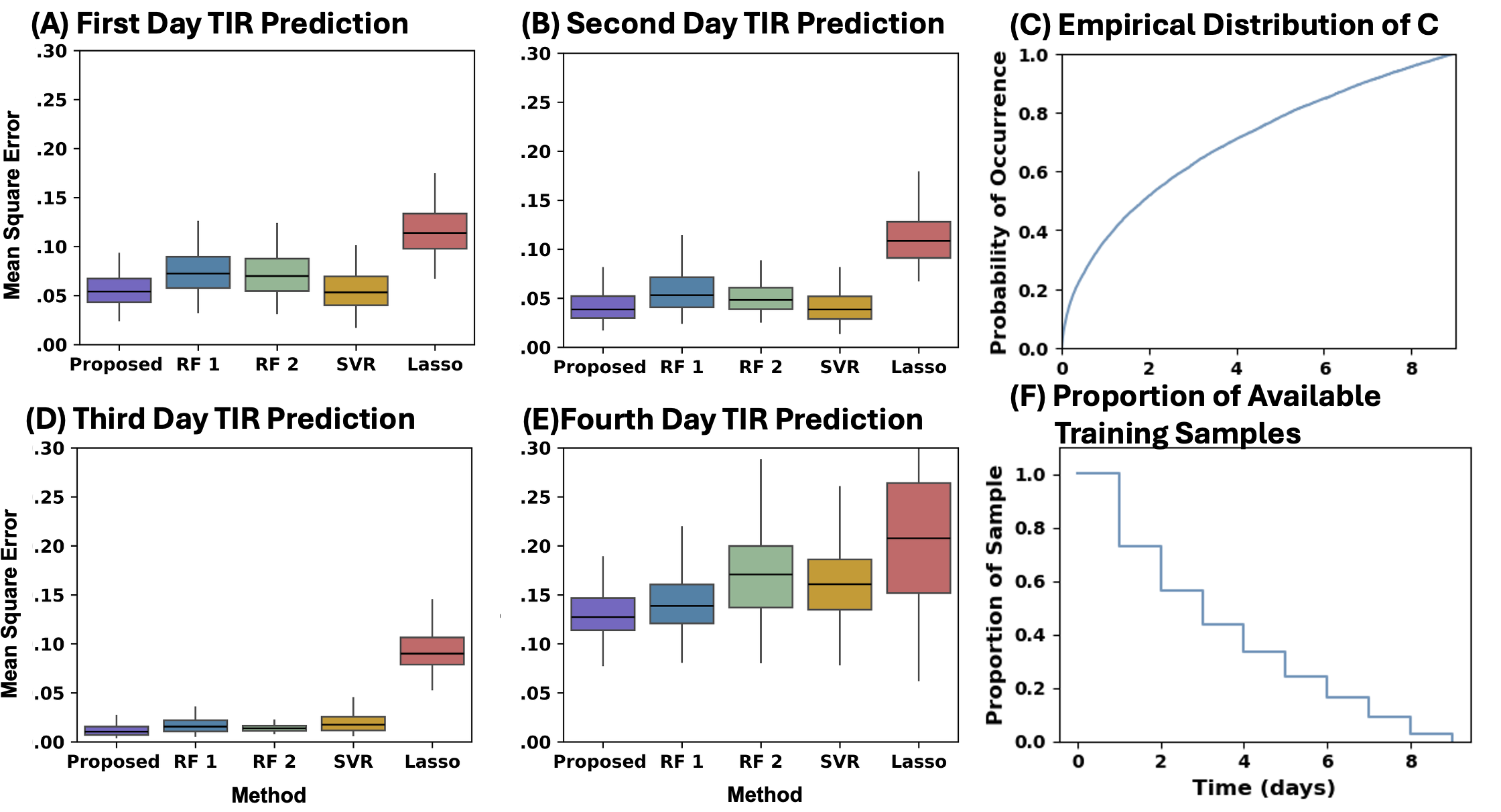}
    \caption{Mean squared error (MSE) for dynamic prediction of next-day TIR in Scenario 5 with $n=350$. (A)--(E): First to fourth-day predictions. (C) and (F): Summary plots showing the empirical distribution of CGM follow-up duration $C$ and the proportion of samples available for training over time.}
\end{figure}

\section{Additional Results for the Real Data Application}

Table S2 presents summary statistics for patient baseline characteristics and CGM follow-up duration in the real data example. The dataset includes demographic factors (e.g., age, gender, race), clinical variables (e.g., BMI, HbA1c, diabetes duration), social history, comorbidities, and CGM metrics such as the first-day average glucose level and follow-up duration. These covariates are used as potential predictors in the analyses presented in Section 4 in the main text.

The cohort is composed predominantly of middle-aged adults (mean age: 56.4 years, SD = 11.1), with a high prevalence of obesity (mean BMI: 34.1 $\mathrm{kg/m^2}$, SD = 10.5) and poorly controlled diabetes (mean HbA1c: 9.4\%, SD = 2.4). Participants had an average diabetes duration of 14.1 years (SD = 9.8), indicating long-term disease burden. The average time to the end of CGM  is 66.7 hours with standard deviation, 32.0 hours. 

\begin{table}
\centering
\caption{Real Data Example: Summary statistics for patient baseline characteristics and CGM follow-up duration.}
\label{tab:appendixbaselinecharacteristics}
\resizebox{\linewidth}{!}{%
\begin{tabular}{ll}
\hline
\textbf{Variable} & \textbf{Overall (N = 233)} \\
\hline
\textbf{Treatment Group, n (\%)} & POC: 160 (68.7), CGM: 73 (31.3) \\
\textbf{Gender, n (\%)} & Female: 100 (42.9), Male: 133 (57.1) \\
\textbf{Race, n (\%)} & Black: 167 (71.7), Other: 66 (28.3) \\
\textbf{Age (years), Mean (SD)} & 56.4 (11.1) \\
\textbf{BMI ($\mathrm{kg/m^{2}}$), Mean (SD)} & 34.1 (10.5) \\
\textbf{Historical HbA1c (\%), Mean (SD)} & 9.4 (2.4) \\
\textbf{Diabetes Duration History (years), Mean (SD)} & 14.1 (9.8) \\
\textbf{Alcohol Use (Categories 1--3), n (\%)} & 1: 50 (21.5), 2: 180 (77.3), 3: 3 (1.3) \\
\textbf{Drug Use (Categories 1--3), n (\%)} & 1: 23 (9.9), 2: 208 (89.3), 3: 2 (0.9) \\
\textbf{Smoking Status (Categories 1--3), n (\%)} & 1: 34 (14.6), 2: 198 (85.0), 3: 1 (0.4) \\
\textbf{Diagnoses Present, n (\%)} & GI: 10 (4.3), Infectious: 74 (31.8), Pulmonary: 13 (5.6), \\
& Renal: 9 (3.9), Other: 29 (12.4) \\
\textbf{1\textsuperscript{st} Day Avg Glucose (mg/dL), Mean (SD)} & 182.9 (49.8) \\
\textbf{Follow-up Duration (hours), Mean (SD)} & 66.7 (32.0) \\
\hline
\end{tabular}%
}
\end{table}

\end{document}